# A Unified Mathematical Model for Anisotropic Growth of Metal Nanocrystals

*José Adriano da Silva*[a]

[a]Independent researcher, Taquarana, Alagoas, Brazil.

## ABSTRACT

Understanding the physicochemical mechanisms governing anisotropic growth of metal nanocrystals remains a fundamental challenge in colloidal nanoscience. Here, we develop a unified mathematical framework that extends a previously proposed model for single-crystalline gold nanorods to selective Ag overgrowth on Pd nanocubes, Ag nanowire growth, and Au nanobipyramid formation. The framework distinguishes metal supply from crystalline incorporation, allowing mobile adatoms to migrate toward kinetically favorable incorporation sites. For Ag overgrowth on Pd nanocubes, stochastic simulations reproduce six of the seven experimentally reported characteristic face counts, while suppression of adatom capture reveals its importance in restricting further nucleation and preserving symmetry breaking. For Ag nanowires, surface migration and geometric amplification of terminal capture quantitatively describe the morphological evolution without explicitly requiring facet-selective polyvinylpyrrolidone adsorption or preferential metal arrival at the tips. For Au nanobipyramids, the competition between surface migration, lateral incorporation, and finite terminal reactivity accounts for distinct growth regimes, ranging from nearly constant equatorial width to substantial transverse growth. The results identify two distinct origins of preferential incorporation sites, which can emerge dynamically through nucleation or originate from the seed structure. This unified framework establishes a common physicochemical basis for interpreting distinct manifestations of anisotropic nanocrystal growth and provides experimentally testable predictions connecting surface adatom kinetics, particle geometry, and morphological evolution.

# 1. INTRODUCTION

Controlling the morphology of metal nanocrystals is essential for tailoring their optical, catalytic, and electronic properties.[1] Anisotropic growth depends on seed crystallography, surface chemistry, precursor reduction, and the mobility of newly generated metal atoms.[2] A central mechanistic question is whether preferential crystalline incorporation requires preferential initial deposition. In our previous model for single-crystalline gold nanorods (SC-AuNRs), surface migration allows adatoms supplied to lateral regions to contribute to longitudinal growth.[3] Experimental evidence of asymmetric interfacet migration in pentatwinned gold nanorods (PT-AuNRs) supports the distinction between deposition and incorporation sites.[4] The present study investigates whether this principle extends to systems with different geometries, crystallographic structures, and deposited metals.

Selective Ag overgrowth on Pd nanocubes (PdNCs) illustrates symmetry breaking among six initially equivalent $\{100\}$ faces. Zhu et al. showed that the number of faces undergoing overgrowth depends on precursor injection rate, temperature, and poly(vinylpyrrolidone) (PVP) concentration, among other synthesis variables.[5] Stable Ag islands can capture mobile adatoms, reducing the population available for further nucleation.[6,7] Interfacet migration may therefore favor the growth of existing islands over nucleation on uncovered faces. This competition is further influenced by the chemical distinction between Pd and Ag. Preferential longitudinal growth of Ag nanowires (AgNWs) has conventionally been attributed to selective PVP adsorption on lateral $\{100\}$ facets.[8] However, Xu et al. found that PVP alone does not provide significant facet-selective passivation in the absence of chloride ions.[9] Chen et al. showed that the difference in equilibrium PVP affinity for Ag$\{100\}$ and Ag$\{111\}$ is insufficient to explain AgNC formation through thermodynamic control, supporting a kinetic interpretation.[10] Whether facet-selective PVP binding is necessary for sustained AgNW elongation remains unresolved. Surface migration toward preferential terminal incorporation sites offers an alternative kinetic mechanism whose contribution can be quantified through the relationship between the adatom migration length and the evolving wire dimensions. Gold nanobipyramids (AuNBPs) provide a distinct example in which fivefold twinning constrains the growth geometry without uniquely determining the persistent surface orientations.[11] Differences in adatom migration and incorporation at terraces and steps may regulate the relative advancement of inclined facets and the resulting particle dimensions.

Building on the atomistic mechanisms reviewed by Fichthorn[12] and our previous SC-AuNR model,[3] we develop a unified mathematical framework for these three systems. The formulation connects surface migration to competing island nucleation and capture in Ag/Pd overgrowth, longitudinal and transverse growth in AgNWs, and orientation-dependent incorporation and subsequent axial extension in AuNBPs. Comparison with experimental observations examines the extent to which these distinct manifestations of anisotropic growth can be described through common physicochemical principles.

# 2. THEORETICAL MODEL AND MATHEMATICAL FORMULATION

## 2.1. General physicochemical principles

Based on the physical mechanisms underlying anisotropic metal nanocrystal growth discussed by Fichthorn,[12] and supported by experimental evidence of interfacet adatom migration,[4] we formulate a continuous kinetic description in which metal supply, surface migration, and crystalline incorporation are treated as distinct but interconnected processes. Experimental studies have demonstrated that the interplay between precursor reduction, surface diffusion, and heterogeneous nucleation can determine both the initiation and persistence of anisotropic growth.[13] The mathematical framework is established on the following three general physicochemical premises:

(i) Precursor reduction supplies metal atoms to the nanocrystal surface, either through solution-phase reduction followed by deposition or through direct surface reduction.[14] These atoms may temporarily exist as mobile adatoms before incorporation into the crystal lattice (ref 15);

(ii) Mobile adatoms can migrate along the surface and between facets, as supported by experimental investigations of surface atomic mobility.[4,15] Within a region of approximately uniform surface chemistry, their collective transport can be approximated by Fickian diffusion;

(iii) Mobile adatoms may undergo crystalline incorporation, participate in the formation of stable surface nuclei, or return to the surrounding medium. The corresponding rates depend on the local surface chemistry and crystallographic environment. In particular, heterogeneous nucleation is sensitive to supersaturation, surface passivation, and differences in nucleation barriers among crystallographically and geometrically distinct surface sites.[16,17]

Let $P$ denote the amount of reducible precursor expressed as a number of metal atoms, $I(t)$ the rate of precursor addition at time $t$, and $R_{red}$ the rate of precursor reduction. Conservation of the precursor population (premise i) gives

$$\frac{dP}{dt} = I(t) - R_{\mathrm{red}} \tag{1}$$

Let $\Gamma$ be the areal density of mobile adatoms, $F$ their arrival rate per unit area, and $J_s$ their surface flux. The surface is treated as locally stationary over the characteristic adatom lifetime. Dilution of the mobile population due to surface expansion is therefore neglected. The incorporation and nucleation sinks are defined without overlap, so that atoms transferred to newly formed stable nuclei are counted only once

$$\frac{\partial \Gamma}{\partial t} = -\nabla_s \cdot \mathrm{J}_s + F - R_{\mathrm{inc}} - R_{\mathrm{nuc}} - R_{\mathrm{des}} \qquad (2)$$

Here $\nabla_s$ is the surface gradient operator, and $R_{\mathrm{inc}}$, $R_{\mathrm{nuc}}$, and $R_{\mathrm{des}}$ denote the rates of crystalline incorporation, consumption by stable nucleus formation, and loss to the surrounding medium, respectively. All source and sink terms have units of atoms per area per time. The surface flux has units of atoms per length per time. Under the Fickian approximation (premise ii),

$$\mathrm{J}_s = -D_s \nabla_s \Gamma, \qquad (3)$$

where $D_s$ is the effective surface diffusivity, with units of area per time. Different facets may have distinct diffusivities and interfacet transport barriers, represented through region-specific coefficients and boundary conditions. To isolate the competition between migration and local incorporation, consider a region with constant $D_s$, negligible nucleation and desorption, and $R_{\mathrm{inc}} = k\Gamma$, where $k$ is the first-order incorporation rate constant (premise iii). Substitution of Equation (3) into Equation (2) yields $\partial \Gamma / \partial t = D_s \nabla_s^2 \Gamma + F - k\Gamma$. For a stationary population with uniform $F$, define the deviation $u = \Gamma - F/k$ from the uniform stationary density. The balance then reduces to $D_s \nabla_s^2 u - ku = 0$, where $\nabla_s^2$ is the surface Laplacian. Along a locally planar surface coordinate $x$, this becomes $d^2u/dx^2 = (k/D_s)u$. Its solutions contain exponential factors $\exp(\pm x/\ell)$, giving the characteristic migration length $\ell$ and the dimensionless competition parameter $\mathrm{Da}$ for a characteristic surface distance $a$

$$\ell = \sqrt{\frac{D_s}{k}}, \qquad \mathrm{Da} = \frac{ka^2}{D_s} = \left(\frac{a}{\ell}\right)^2 \qquad (4)$$

The characteristic migration length follows from the diffusion-incorporation balance derived previously for SC-AuNRs.[3] The mean lifetime against local incorporation and the characteristic diffusion time over distance $a$ are respectively (Equation (5))

$$\tau_{\mathrm{inc}} = \frac{1}{k}, \qquad t_D = \frac{a^2}{D_s} \qquad (5)$$

Consequently, $D_a = t_D/\tau_{\mathrm{inc}}$. The diffusion time used here is a scaling time rather than an exact mean first-passage time. When $a \ll \ell$, migration can redistribute adatoms over the distance $a$ before incorporation, whereas when $a \gg \ell$, incorporation tends to occur near the arrival region. The migration length is a characteristic transport scale, not a maximum displacement. Its value does not independently determine diffusivity and incorporation rate. Equations (1)-(3) provide the general conservation and transport framework, while Equation (4) is its diffusion-incorporation limit.

The following sections adapt this framework to the geometry, surface chemistry, and competing capture processes of each system. The present framework extends the mechanism previously proposed for the anisotropic growth of SC-AuNRs.[3] The three general premises established here retain the physical basis of the original model, namely, the generation of mobile metal adatoms, their migration along the metallic surface, and the competition between surface migration and crystalline incorporation. In the particular case of SC-AuNRs, these principles were complemented by additional assumptions: equal incident Au fluxes per unit area on the lateral and tip surfaces, complete crystalline incorporation of adatoms reaching the tip regions, and negligible desorption and transient accumulation of mobile adatoms. These assumptions, together with the cylindrical representation of the SC-AuNRs, allowed the derivation of analytical relationships between surface migration and longitudinal and transverse growth rates. In the following sections, the same three general premises are complemented by additional considerations specific to each nanocrystal system.

## 2.2. Conservation of metal and growth of the interface

To connect surface kinetics to morphology, let $M_i$ be the number of atoms incorporated in crystalline region $i$ and $A_i$ its area. If $R_i$ is the total rate of incorporation per unit area, including any stable nuclei counted in that region, then

$$\frac{dM_i}{dt} = \int_{A_i} R_i \, dA, \qquad v_i = \Omega R_i, \qquad (6)$$

The local relation follows from $dM_i = R_i \, dA \, dt$ and $dV_i = \Omega \, dM_i$. Since normal interface advancement gives $dV_i = v_i \, dA \, dt$, equating the two volume increments yields $v_i = \Omega R_i$ and $\Omega$ is the atomic volume of the deposited metal. For heterometallic growth, the volume used is that of the deposited phase within the approximation of an unstrained bulk atomic volume. The normal velocity is thus determined by incorporation rather than by arrival alone. Integration of the surface balance over the entire closed particle cancels internal migration fluxes, provided that flux leaving one region enters the neighboring region. If all reduced metal reaches the surface and no metal is lost, the total number of precursor, mobile and incorporated atoms obeys

$$P + N_{mob} + \sum_i M_i = P(0) + N_{mob}(0) + \sum_i M_i(0) + \int_0^t I(u) \, du \qquad (7)$$

With $N_{\mathrm{mob}} = \int \Gamma \, dA$, the integrated surface balance gives $d(N_{\mathrm{mob}} + \sum_i M_i)/dt = R_{\mathrm{red}}$ under the stated assumptions. Adding Equation (1) and integrating in time gives Equation (7). All populations and supply rates must refer to the same particle or ensemble. Equation (7) assumes that all reduced metal atoms reach the nanocrystal surface and remain either as mobile adatoms or as atoms incorporated into the crystalline lattice. If reduced metallic species persist in solution or form transient aggregates, their populations must also be included in the metal balance. An important consequence of this formulation is that the rate of metal supply and the spatial distribution of crystalline incorporation can be treated separately. Under conditions of complete incorporation, surface migration can modify the relative growth rates of different crystalline regions without altering the total amount of metal ultimately incorporated. This distinction provides the basis for adapting the general formulation to the specific geometrical and kinetic characteristics of each system investigated here.

## 2.3. Selective heterometallic overgrowth on PdNCs

For Ag deposition on PdNCs, the six initially equivalent {100} faces need not grow at the same rate. Studies by Peng et al. showed that surface passivation and the competition between metal deposition and surface diffusion influence heterogeneous nucleation and the growth of Pd nanocrystals.[13,18] In Ag/Pd overgrowth, the chemical distinction between the substrate and the deposited metal introduces an additional mechanism of symmetry breaking. Once a stable Ag island forms, mobile Ag adatoms can contribute to its growth instead of forming new nuclei on uncovered Pd faces. The general premises (i-iii) are therefore complemented by the following system-specific premises:

(iv) The PdNC is initially represented by six equivalent {100} faces connected through shared edges.[5] Surface migration allows mobile Ag adatoms to move between adjacent faces, represented by symmetric exchange in the face-resolved model (ref 2);

(v) Stable Ag islands act as additional capture sites for mobile adatoms.[6,7] Between nucleation events, island capture is approximated by first-order kinetics in the local mobile population, with a capture coefficient that may depend on island size. Desorption is neglected;

(vi) Stable nucleation on an uncovered Pd face is treated as a stochastic process that consumes a critical population of mobile Ag atoms.[6] Its rate depends on the local mobile concentration and surface accessibility, reflecting the influence of supersaturation and nucleation barriers (ref 16, 17).

These premises establish a competition between the formation of new islands and the growth of existing ones. An Ag island can capture adatoms supplied to its own face or transported from neighboring faces. This reduces the mobile population available for nucleation elsewhere. Conversely, increasing the supply of Ag atoms can sustain a mobile population sufficiently large for additional faces to become active. The concentration dependence of nucleation and the conservation of metal during migration, capture and nucleation are derived in Section S1 of the Supporting Information. The competition can be illustrated in the limit of rapid interfacet redistribution, constant supply and equivalent island capture coefficients. The stationary mobile Ag population relative to that in the absence of islands is

$$C_m^*/C_0^* = 1/(1 + mk_c/k_b) \tag{8}$$

Here $C_m^*$ and $C_0^*$ are the stationary mobile populations with m active faces and without islands, respectively. The coefficients $k_c$ and $k_b$ describe effective capture per active face and background incorporation, respectively, with $k_b > 0$. Equation (8) shows that increasing the number of active faces or their capture efficiency decreases the population available for further nucleation. This limiting relationship illustrates the mechanism but does not establish that rapid redistribution occurs experimentally or determine which faces become active.

Zhu et al. demonstrated that the number of faces undergoing Ag overgrowth can be controlled through synthesis conditions.[5] Zeng et al. showed that regulating Ag atom generation enables the formation of Pd-Ag hybrid dimers, eccentric nanobars and core-shell nanocrystals.[19] To connect these observations to the proposed mechanism, the numerical model includes a finite precursor reservoir and the progressive replacement of exposed Pd by deposited Ag. In the reduced kinetic implementation, precursor reduction associated with exposed Pd supplies a common mobile Ag reservoir, whereas reduction associated with deposited Ag contributes directly to existing islands. Island capture depletes the mobile reservoir, and stable nucleation transfers a critical amount of Ag to a previously uncovered face. A quasi-stationary spatial field and an effective accessibility law determine the relative activation rates of uncovered faces. Cooperative accessibility is an additional hypothesis rather than a consequence of diffusion alone. This implementation is motivated by the face-resolved balance but does not integrate the six local mobile populations explicitly or retain background incorporation as a separate sink. The precursor addition protocol determines the supply to the precursor reservoir. Temperature and nominal added NaOH concentration regulate the effective Pd-associated reduction rate, while temperature, PVP concentration and molecular weight enter the accessibility law. Seed size enters the geometric and population scales. The number of active faces is obtained by evolving the reservoirs and sampling nucleation events rather than prescribing the final morphology. The rate laws and numerical procedure are given in Section S2, and the statistical selection of spatial arrangements is examined in Section S3. The kinetic coefficients are calibrated effective parameters rather than independently measured elementary rate constants.

## 2.4. Longitudinal growth of AgNWs

Sun et al. attributed the preferential longitudinal growth of AgNWs to PVP adsorption on the lateral {100} facets, which inhibits their growth relative to the terminal {111} facets.[8] However, Xu et al. demonstrated that, in the absence of chloride ions, PVP does not provide significant facet-selective passivation of these surfaces.[9] Xu and Wiley also showed that crystallographic defects favor Ag incorporation at the tips.[20] These observations motivate a mechanism in which Ag adatoms supplied to the lateral surfaces migrate toward terminal regions where incorporation is kinetically more favorable. The general premises (i-iii) are complemented by the following system-specific premises:

(iv) The elongated, fivefold-twinned Ag seed is represented by an effective cylinder of length L and diameter d, with two equivalent terminal regions (ref 8, 21);

(v) Following the separation between metal supply and incorporation adopted for SC-AuNRs,[3] Ag adatoms are assumed to arrive uniformly per unit area on the lateral and terminal surfaces, with a common flux F that may vary with time. This hypothesis isolates the contribution of surface redistribution from preferential arrival (ref 9);

(vi) Motivated by theoretical studies of fivefold-twinned Ag nanocrystals,[21,22] lateral migration is represented by axial diffusion with constant effective diffusivity $D_s$ and first-order local incorporation rate k. Explicit nucleation and desorption are neglected during the modeled growth interval;

(vii) The tips are treated as perfectly absorbing boundaries for mobile lateral adatoms, and Ag supplied directly to the tips is incorporated there.[8,20] This approximation represents rapid attachment relative to diffusive escape rather than a claim of certain capture at every microscopic encounter;

(viii) For temporal fitting only, the common supply flux is represented by an effective exponential decay, following the phenomenological approximation adopted for SC-AuNRs.[3] This closure is not required to determine the morphological trajectory.

Under premises (iv-vii), the competition between migration and local incorporation determines the fraction $P_m$ of adatoms arriving on the lateral surface that reach either tip before incorporation. Using the characteristic migration length $\ell$ defined in Equation (4), the mean capture probability is

$$P_m = \frac{1}{L} \int_{-L/2}^{L/2} p(x)\, dx = \frac{2\ell}{L} \tanh\left(\frac{L}{2\ell}\right) \tag{9}$$

When the wire is short relative to the migration length, a large fraction of lateral adatoms can reach the tips. As the wire becomes longer, a progressively larger fraction incorporates along the lateral surface. Nevertheless, the large lateral area can supply substantial amounts of Ag to the comparatively small terminal regions. With $\Omega$ denoting the atomic volume of Ag, conservation of metal gives the transverse and longitudinal growth rates

$$\frac{dd}{dt} = 2\Omega F(1 - P_m) \tag{10}$$

$$\frac{dL}{dt} = 2\Omega F\left(1 + \frac{2L}{d} P_m\right) \tag{11}$$

The fraction $1 - P_m$ contributes to lateral growth, whereas $P_m$ contributes to terminal growth in addition to the Ag supplied directly to the tips. The factor $2L/d$ reflects the ratio of lateral to combined terminal area. Thus preferential longitudinal growth can arise without preferential initial arrival at the tips. The uniform flux and perfect terminal capture remain modeling assumptions, not unique consequences of the experimental evidence. Dividing the transverse growth rate by the longitudinal growth rate eliminates the common positive supply flux, yielding the morphological trajectory

$$\frac{dd}{dL} = \frac{1 - P_m}{1 + 2LP_m/d} \tag{12}$$

This relationship determines the morphological evolution for a specified initial geometry and constant effective migration length, independently of the temporal supply law. The aspect ratio (AR) follows from $L/d$. Predicting dimensions as functions of time additionally requires a supply law. The first-passage derivation, conservation balance and morphological calibration are presented in Section S4, while the temporal closure and its limitations are discussed in Section S5 of the Supporting Information.

## 2.5. Formation of AuNBPs from decahedral seeds

The growth of AuNBPs considered here originates from PT Au decahedral seeds. However, depending on the synthesis conditions, these seeds can follow different morphological pathways, including the formation of PT-AuNRs. The physicochemical processes governing the initial symmetry breaking and the selection of a particular growth pathway are beyond the scope of the present model. Zhang et al.[23] observed an initial rounding of the decahedral seeds by etching, followed by preferential deposition on their side surfaces and the formation of truncated bipyramids terminated by {110} facets. Subsequent growth occurred predominantly along the fivefold axis, with little variation in the equatorial width. Based on these observations, the present formulation investigates how competition between surface adatom migration and crystalline incorporation regulates axial and equatorial growth after the bipyramidal morphology has been established. The three general physicochemical premises (i-iii) established in Section 2.1 are retained. To apply them to AuNBP growth, we introduce the following system-specific premises:

(iv) The five twinned domains constrain the symmetry of the growing interface. The established truncated AuNBP is represented by an ideal pentagonal bipyramid with a fixed inclined facet orientation and two equivalent terminal faces. The equatorial width W is twice the circumradius of the pentagonal cross section, and L is the total axial length. The ideal geometry neglects twin strain and does not predict the facet orientation;

(v) Au adatoms are supplied uniformly per unit area to lateral and terminal surfaces with a common flux F. Lateral adatoms undergo effective surface diffusion with diffusivity $D_s$ and first-order local incorporation rate k. In the efficient-capture limit, the terminal regions are treated as perfectly absorbing boundaries, and directly supplied terminal adatoms incorporate locally. This approximation is subsequently generalized to finite terminal reactivity in Section S7. Explicit desorption and island nucleation are neglected in this reduced description. These assumptions isolate the contribution of redistribution from preferential initial arrival.

For a fixed $\{11j\}$ orientation in the ideal FCC geometry, the angle $\alpha$ between the inclined surface and the fivefold axis determines the limiting AR of the untruncated pentagonal bipyramid

$$\rho^* = \frac{j \cos(36°)}{\sqrt{2}} \tag{13}$$

The ratio r between terminal and equatorial widths is $r = 1 - \frac{L}{\rho^* W}$, and the inclined migration distance from the equator to a terminal face is $s = \frac{L}{2 \cos \alpha}$, with $\tan \alpha = \frac{\sqrt{2}}{j}$. The lateral and combined terminal areas are denoted by $A_s$ and $A_t$. The mean terminal capture probability $P_m$ is calculated from the diffusion-incorporation equation on a surface of decreasing perimeter, as derived in Section S6. With $\Omega$ denoting the atomic volume of Au, conservation of incorporated metal gives

$$\frac{dW}{dt} = \frac{2\Omega F(1 - P_m)}{\cos 36° \cos \alpha} \tag{14}$$

$$\frac{dL}{dt} = 2\Omega F[1 + \frac{A_s}{A_t} P_m] \tag{15}$$

The lateral incorporation fraction contributes to equatorial growth, whereas the transferred fraction and direct terminal supply contribute to axial extension. Eliminating the common positive supply flux yields

$$\frac{dW}{dL} = \frac{1 - P_m}{cos\ 36° \ cos\ \alpha\ [1 + (\frac{A_s}{A_t})P_m]} \tag{16}$$

Equation (16) determines the morphological trajectory for a specified initial geometry, fixed orientation and effective migration length $\ell$ defined in Equation (4). The equatorial width is calculated rather than prescribed. The formulation applies while $r > 0$ and does not describe the disappearance of the terminal truncation or subsequent changes in facet orientation. Section S6 derives the geometry, capture probability and conservation balance. Section S7 describes the numerical integration, the extension to finite terminal reactivity and comparison with experimental dimensions. No temporal supply law is imposed.

# 3. RESULTS AND DISCUSSION

## 3.1. Selective heterometallic overgrowth on PdNCs

Each simulation follows the growth of one initially uncovered PdNC from the beginning of Ag precursor addition to the end of the reaction. During this time, Ag is generated, captured by existing deposits or used to form new stable nuclei on uncovered faces. Nucleation is sampled probabilistically, so repeated simulations under identical synthesis conditions can produce different numbers of active faces. An active face is a face on which a stable Ag nucleus has formed, not necessarily a completely covered face. For each synthesis condition, 512 independent simulated growth histories, hereafter termed trajectories, were generated (Section S2).

Figure 1a shows how frequently nucleation proceeds from one face count to the next before the reaction ends. For example, a probability of 42% for the transition from three to four faces means that, among the simulated particles that formed Ag deposits on at least three faces, only 42% formed a deposit on at least one more face. The remaining 58% ended with exactly three active faces. Under slow injection, the probability of progressing from one to two faces increases from 18% at 0 °C to 58% at 20 °C. For single-dose addition at 60 °C, decreasing PVP from 156.7 to 19.6 mM increases the probability of progressing from three to four faces from 42% to 100% in the sampled trajectories. These trends reflect the combined effects of mobile Ag availability and surface accessibility.

The successive probabilities in Figure 1a determine the distribution of final face counts. To end with exactly three active faces, for example, a particle must first progress from one to two faces, then from two to three, and finally fail to activate a fourth face. Combining these probabilities for condition 3 gives a probability of approximately 47% of ending with three faces, the most frequent outcome for this condition (Section S8). Figure 1b reports this most frequent count (the mode) for each synthesis condition and compares it with the experimental characteristic count. The model reproduces six of the seven experimental counts, predicting three rather than two faces for rapid injection at 20 °C. Both panels summarize the same simulations and are not independent predictions. To identify the role of adatom capture, the simulations were repeated under the same synthesis conditions with only the transfer of mobile Ag from the reservoir to existing islands disabled. This is the calculation labeled “Without capture” in Figure 1b. Ag generation, nucleation, spatial redistribution and direct precursor reduction associated with deposited Ag remain operative. Without this transfer, mobile Ag can accumulate and become available for nucleation on other faces. The modal count increases to six under both slow-injection conditions, and the mean count increases under all seven conditions (Section S8). This comparison identifies capture by existing islands as a mechanism that restricts further nucleation within the calibrated model, rather than representing a separate synthesis experiment.

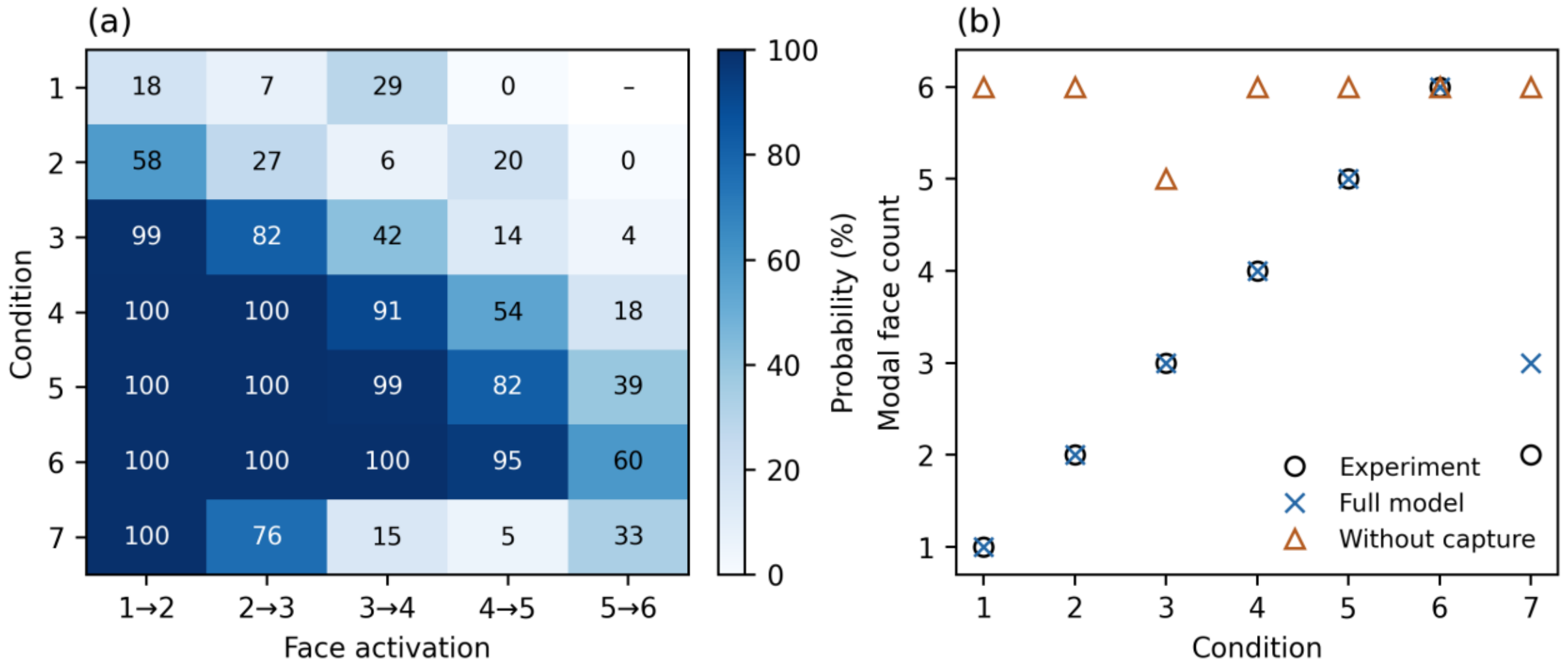

**Figure 1.** (a) Conditional probability (%) of activating at least one additional face, calculated from the final face-count distributions. Dashes indicate transitions for which no trajectory reached the initial face count. (b) Experimental characteristic counts from Zhu et al. and simulated modal counts for the full model and for the counterfactual calculation with transfer of mobile Ag to existing islands disabled. Conditions 1 and 2 correspond to injection at 1 mL/h, 156.7 mM PVP, no added NaOH, and 0 and 20 °C, respectively. Conditions 3-6 correspond to single addition at 60 °C, 3.4 mM added NaOH, and 156.7, 39.2, 27.4 and 19.6 mM PVP, respectively. Condition 7 corresponds to injection at 30 mL/h, 20 °C, 156.7 mM PVP and no added NaOH. Each simulated condition uses 512 trajectories.

Figure 2 illustrates the proposed physical mechanism. Following the formation of a stable Ag nucleus, mobile Ag generated on exposed Pd can migrate across facet boundaries and become incorporated into the existing island. Precursor reduction associated with deposited Ag provides an additional growth pathway. When capture dominates over the generation of mobile Ag, the first island depletes the population available for nucleation elsewhere, preserving the initial symmetry breaking. When mobile Ag remains sufficiently abundant and uncovered faces are accessible, additional islands can nucleate and compete for the incoming metal. The simulations support this competition as a plausible origin of selective overgrowth, rather than independently establishing the microscopic migration mechanism.

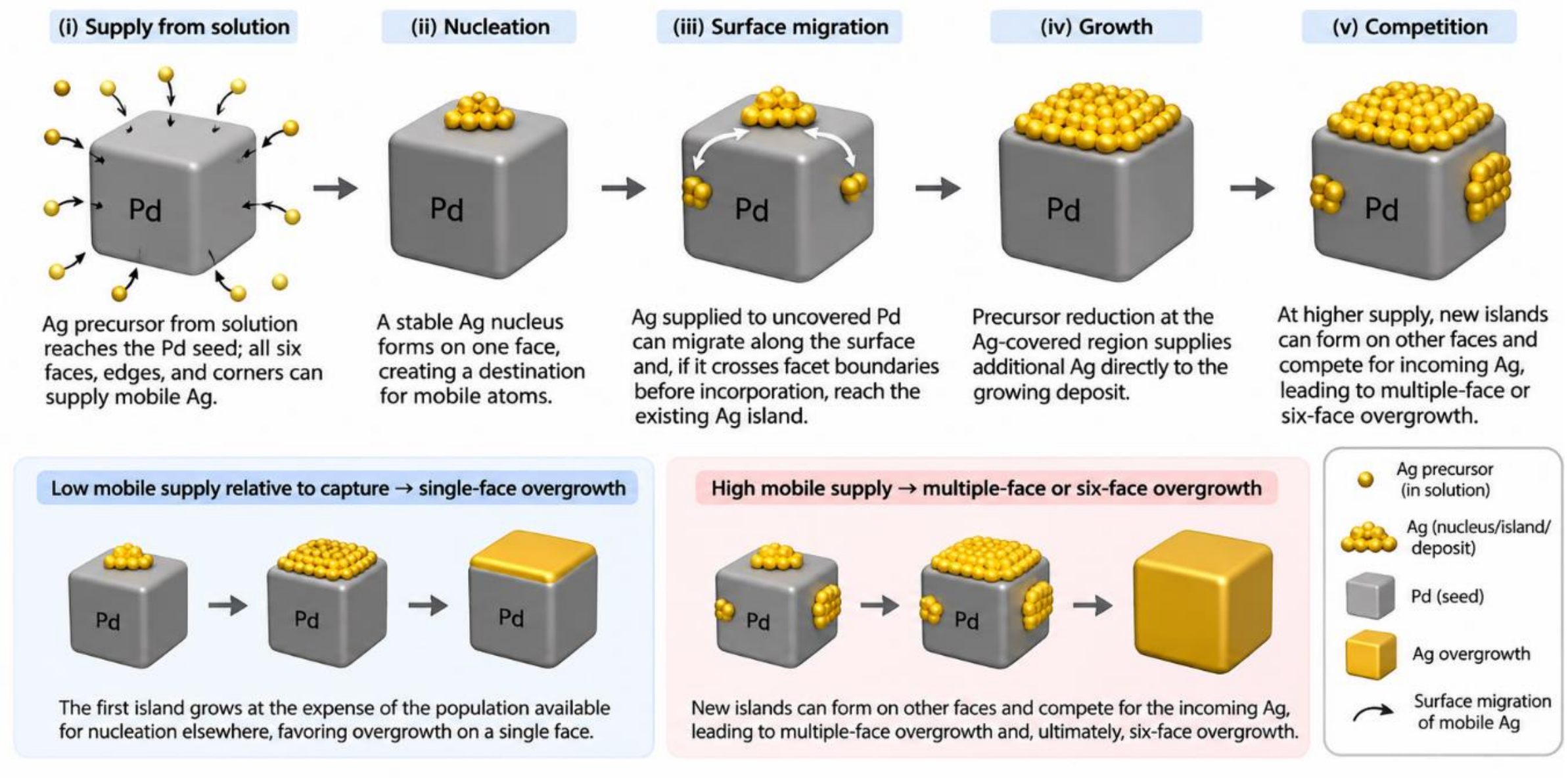

**Figure 2.** Schematic representation of selective Ag overgrowth on PdNCs through competition between mobile Ag generation, interfacet migration, capture by existing islands and nucleation on uncovered faces. Reduction associated with deposited Ag provides a parallel contribution to island growth.

## 3.2. Longitudinal Growth of AgNWs

The geometric amplification of terminal incorporation is particularly important for AgNWs because the lateral surface area is much larger than the combined surface area of the two tips. Equations (10) and (11) show that the fraction of lateral adatoms reaching the tips is amplified by the area ratio $2L/d$ in the longitudinal growth rate. Even as the mean terminal capture probability decreases with increasing wire length, this geometrical factor can sustain preferential longitudinal growth. Thus, a uniform incident Ag flux can produce anisotropic growth through surface redistribution and preferential terminal incorporation, without requiring preferential initial generation of Ag adatoms at the tips. To evaluate this mechanism quantitatively, we used the experimental length and AR reported by Nekahi et al. for a polyol synthesis without intentionally added chloride salts,[24] thereby avoiding additional complications associated with chloride-mediated PVP-Ag interactions.[9] The effective diameter was reconstructed by dividing the reported mean length by the reported mean AR. This quantity need not equal the arithmetic mean of individual AgNW diameters. The observation at 17 min, when elongated structures were already present, defined the initial geometry ($L = 14.41$ μm and $d = 172.37$ nm).

The curves in Figure 3 were obtained directly from the growth rates in Equations (10) and (11). Dividing the transverse rate by the longitudinal rate eliminates the common Ag supply flux and gives the differential equation for diameter as a function of length (Equation (12)). The terminal capture probability at each length is calculated from Equation (9). Starting from the initial geometry, numerical integration of Equation (12) gives the diameter trajectory for a specified effective migration length. The migration length was determined by minimizing the squared deviations between calculated and reconstructed diameters at 30 and 40 min (Equation (S30)). The resulting value of 6.822 μm was then held fixed to calculate the continuous diameter curve in Figure 3a. The AR curve in Figure 3b was obtained by dividing the length by the calculated diameter at each point along the same trajectory, without additional fitting. The numerical procedure and input data are given in Section S4 and Table S1. The observation at 70 min was excluded from calibration. At its observed length of 27.69 μm, the model gives a diameter of 213.53 nm, compared with the reconstructed experimental value of 214.87 nm, corresponding to a relative deviation of 0.62%. This comparison tests the morphological trajectory at a reserved length rather than the prediction of growth time.

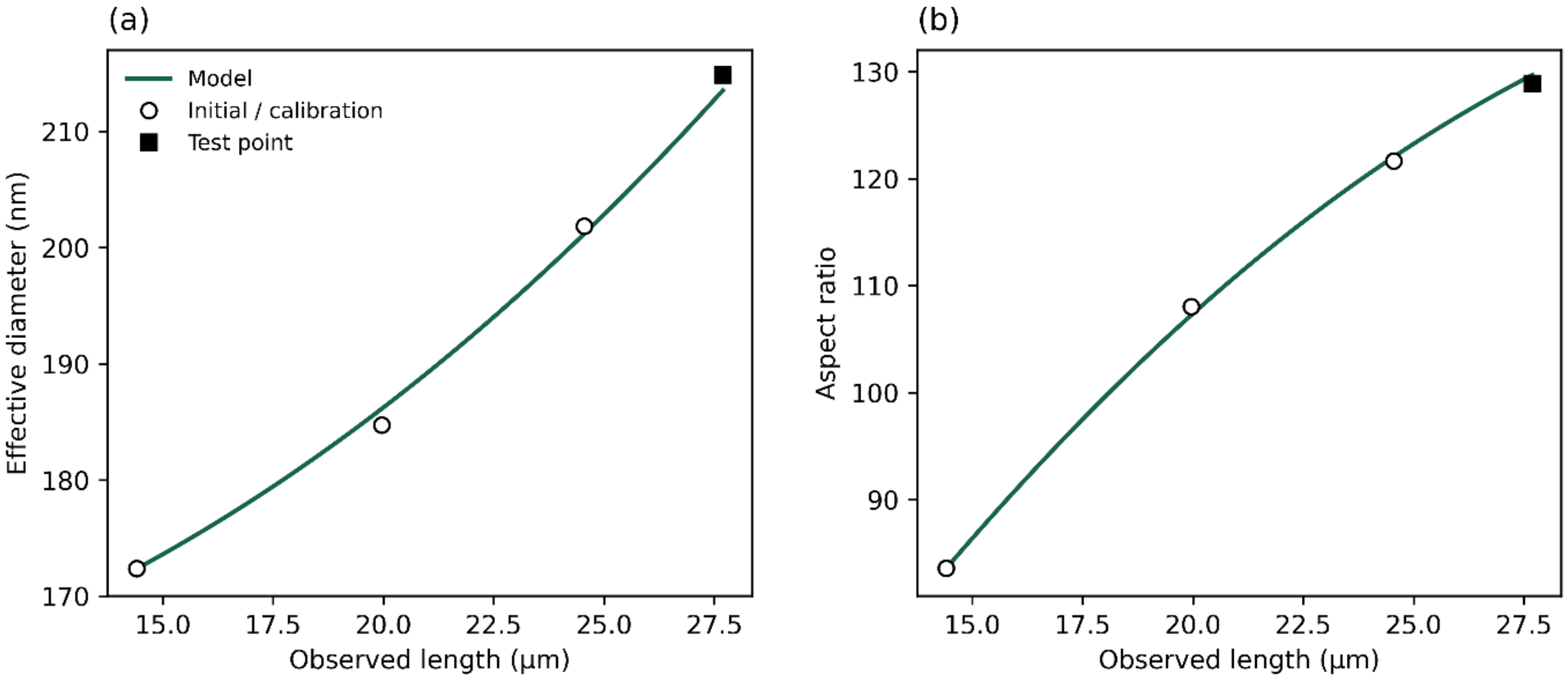

**Figure 3.** (a) Effective diameter and (b) AR as functions of observed nanowire length. Symbols denote estimates from the graph published by Nekahi et al. Open circles denote the initial and calibration observations, and the filled square denotes the reserved final observation. Solid curves represent the same model calculation. AR is derived from length and diameter. Error bars are omitted because uncertainties for the reconstructed observations are unavailable.

The mechanism illustrated in Figure 4 distinguishes the initial supply of Ag from its subsequent incorporation. Adatoms supplied to the lateral {100} facets can incorporate locally or migrate toward the terminal regions, where capture contributes to axial extension together with direct terminal supply. Unlike selective Ag overgrowth on PdNCs, the preferential incorporation regions already exist in the elongated Ag seed, so explicit island nucleation is not required to establish them. Chen et al. attributed Ag nanoparticle shape control to kinetic effects associated with PVP binding rather than thermodynamic stabilization of {100} facets.[10] The present results extend this kinetic interpretation by demonstrating that the morphological evolution of AgNWs can be quantitatively described without explicitly invoking facet-selective PVP adsorption or preferential Ag supply to the tips. Instead, anisotropy emerges from the competition between surface migration and local incorporation, combined with the geometric amplification of terminal capture. This suggests that explicit facet-selective PVP binding is not required to reproduce the observed morphological trajectory of already elongated AgNWs, although its contribution to the underlying kinetic anisotropy cannot be excluded. As the AgNW elongates, the fraction of laterally supplied adatoms reaching the tips decreases, modifying the relative longitudinal and transverse growth rates (Figure 4).

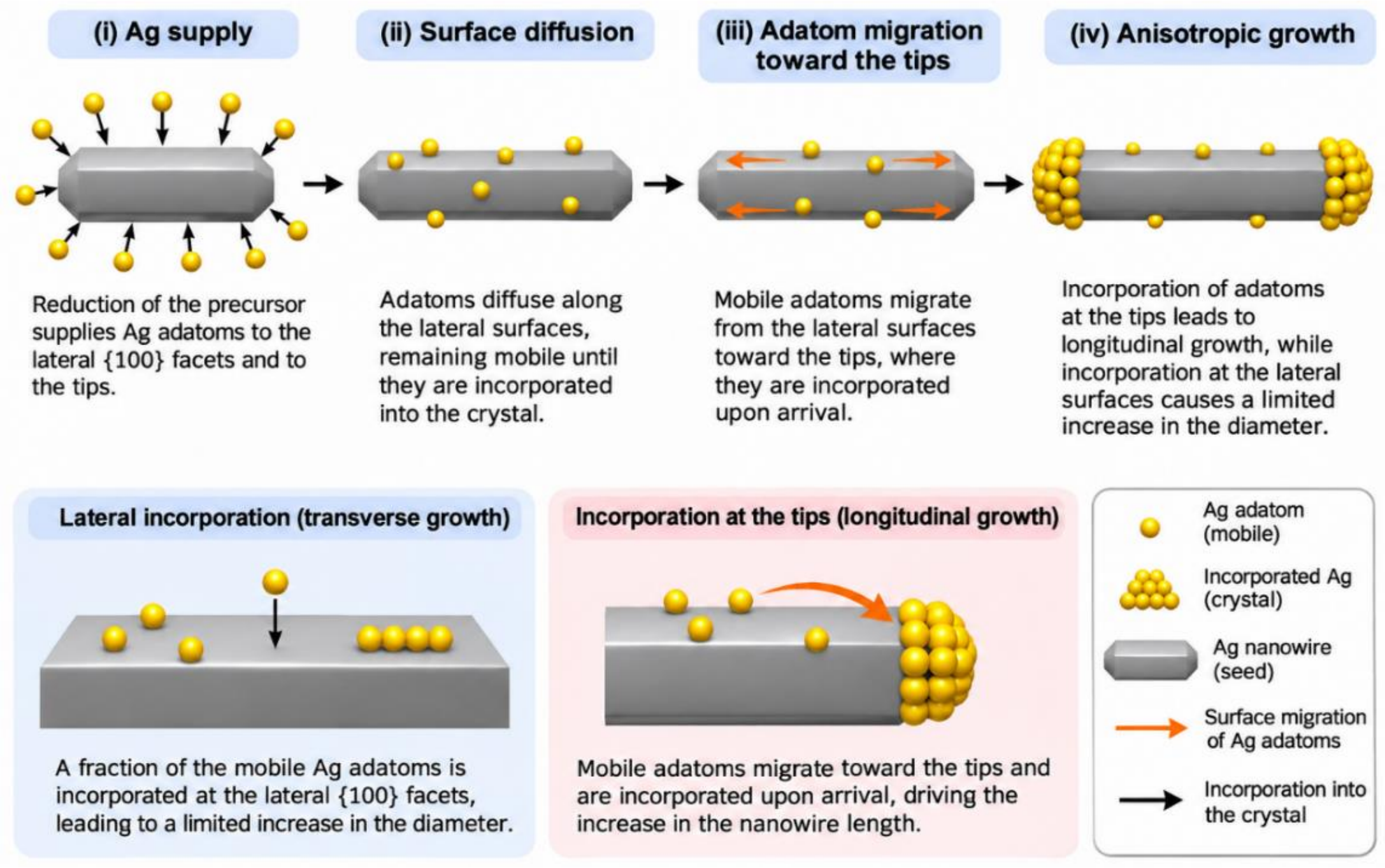

**Figure 4.** Schematic representation of the proposed mechanism for anisotropic AgNW growth. Precursor reduction supplies Ag adatoms uniformly per unit area to the lateral {100} facets and the terminal {111} facets. Mobile adatoms generated on the lateral surfaces can either undergo local crystalline incorporation, contributing to transverse growth, or migrate toward the tips, where they are incorporated upon arrival. Longitudinal growth is therefore sustained by both the direct supply of Ag atoms to the tips and the migration of adatoms initially supplied to the lateral surfaces. The competition between surface migration and local crystalline incorporation determines the relative longitudinal and transverse growth rates, without requiring preferential initial deposition at the tips or explicit island nucleation on the lateral facets.

The agreement indicates that the competition between surface migration and local incorporation originally formulated for SC-AuNRs can also describe the relationship between axial and transverse growth in AgNWs after symmetry breaking. Independent numerical reconstruction confirmed the morphological trajectory, numerical convergence and conservation of the metal supplied to the AgNW. The micrometre-scale migration length remains an effective fitted quantity that constrains the ratio of surface diffusivity to local incorporation rate without identifying either quantity separately. Although the morphological trajectory is reproduced with a relative diameter deviation below 1% at the reserved final point, the exponential supply law fails to extrapolate the temporal evolution accurately. Reconstruction of the effective metal supply indicates approximately sustained growth conditions during the earlier intervals, followed by substantial depletion of the effective supply. These results distinguish the kinetics governing metal supply from those governing its spatial incorporation. Although PVP may influence both processes, the morphological trajectory can be described independently of the temporal supply law and without explicitly prescribing facet-selective polymer adsorption. The corresponding numerical tests and their limitations are discussed in Sections S4 and S5.

### 3.3. Formation of AuNBPs from Decahedral Seeds

Zhang et al.[23] observed initial etching of decahedral Au seeds followed by the formation of truncated bipyramids and subsequent elongation along the fivefold axis with little variation in equatorial width. The present analysis starts at 2 h, after the bipyramidal geometry has been established. As in the AgNW model, uniform incident metal supply is followed by competition between surface migration and local incorporation. The inclined surfaces are prescribed rather than predicted, and the terminal regions are initially treated as efficient incorporation sites. The effective migration length defined in Equation (4) is determined by the ratio of surface diffusivity to the local incorporation rate. Thus, efficient migration does not necessarily require a high absolute diffusivity if local incorporation is sufficiently slow.

Figure 5a shows the calculated equatorial widths for an illustrative fixed {117} envelope initialized at $L = 47.5$ nm and $W = 33$ nm. At the final graphical length of approximately 125 nm, the calculated widths for migration lengths of 20, 40, 80 and 160 nm are 39.42, 34.54, 33.38 and 33.09 nm, respectively, compared with the graphical experimental estimate of 33 nm. The corresponding ARs are shown in Figure 5b. The migration lengths are sensitivity-test values rather than independently determined parameters. The graphical dimensions are used consistently instead of combining them with the final textual length of $120.7 \pm 2.5$ nm. The agreement demonstrates that nearly constant width can emerge from the competition between migration and incorporation without being imposed as a growth condition.

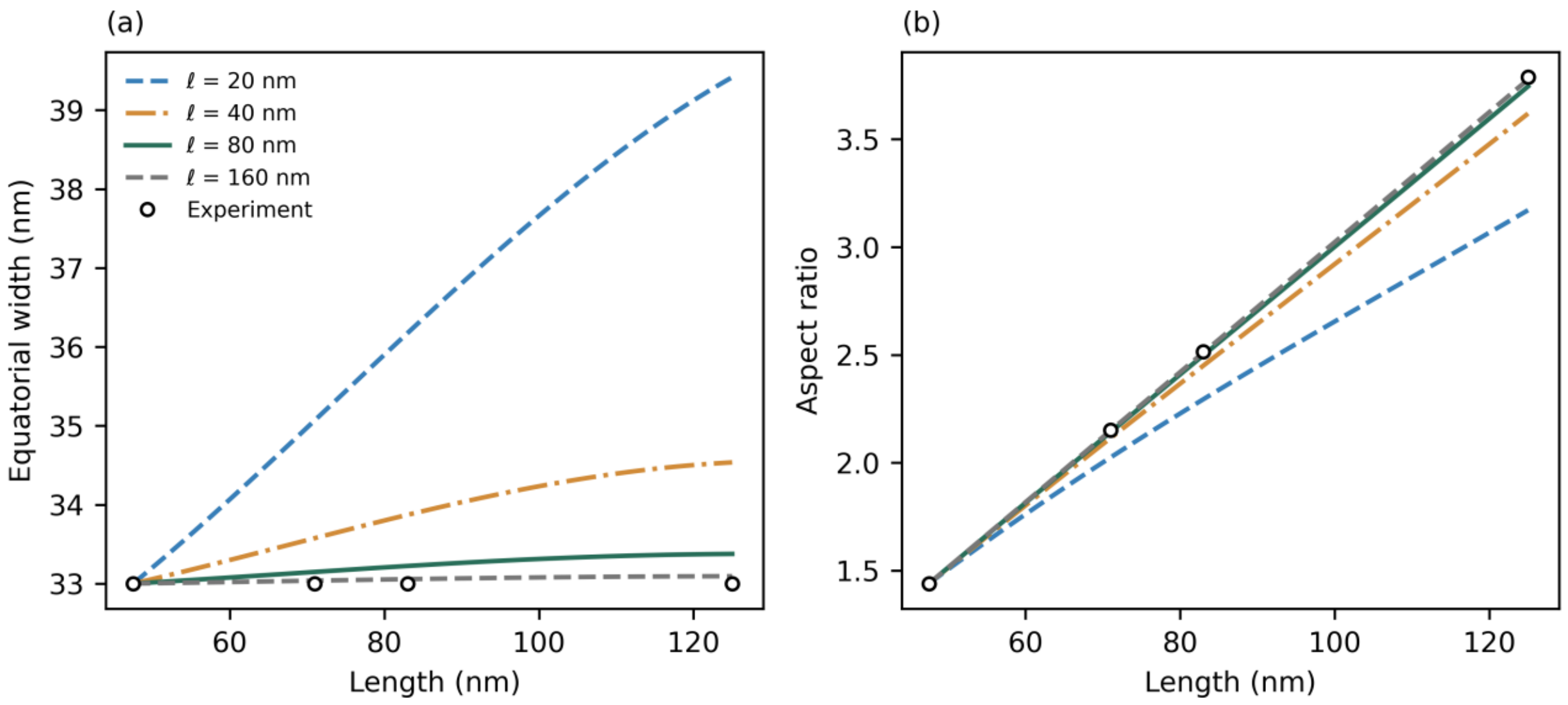

**Figure 5.** (a) Equatorial width and (b) aspect ratio as functions of AuNBP length for four illustrative effective migration lengths and a fixed {117} envelope. Open circles represent approximate graphical dimensions reconstructed from Figure 2b of Zhang et al. Curves are calculated trajectories without imposing constant width. Graphical uncertainties are unavailable.

The decreasing terminal area concentrates the flux redistributed from the inclined surfaces and amplifies axial growth in the efficient-capture regime (Figure 6). Wall et al.[25] demonstrated anisotropic growth of PT-AuNRs without surfactants or polymers, whereas Meena et al.[26] associated AuNBP growth in CTAB with orientation-dependent surfactant coverage and precursor accessibility. These observations indicate that different interfacial environments can favor anisotropy without requiring a universal surfactant-specific mechanism. Zhang et al.[23] used poly(diallyldimethylammonium) chloride (PDDA) and controlled the reductant-to-precursor ratio. Their interpretation emphasizes competition between deposition and diffusion, but does not independently establish the lateral incorporation rate or the direction of the net adatom flux assumed here.

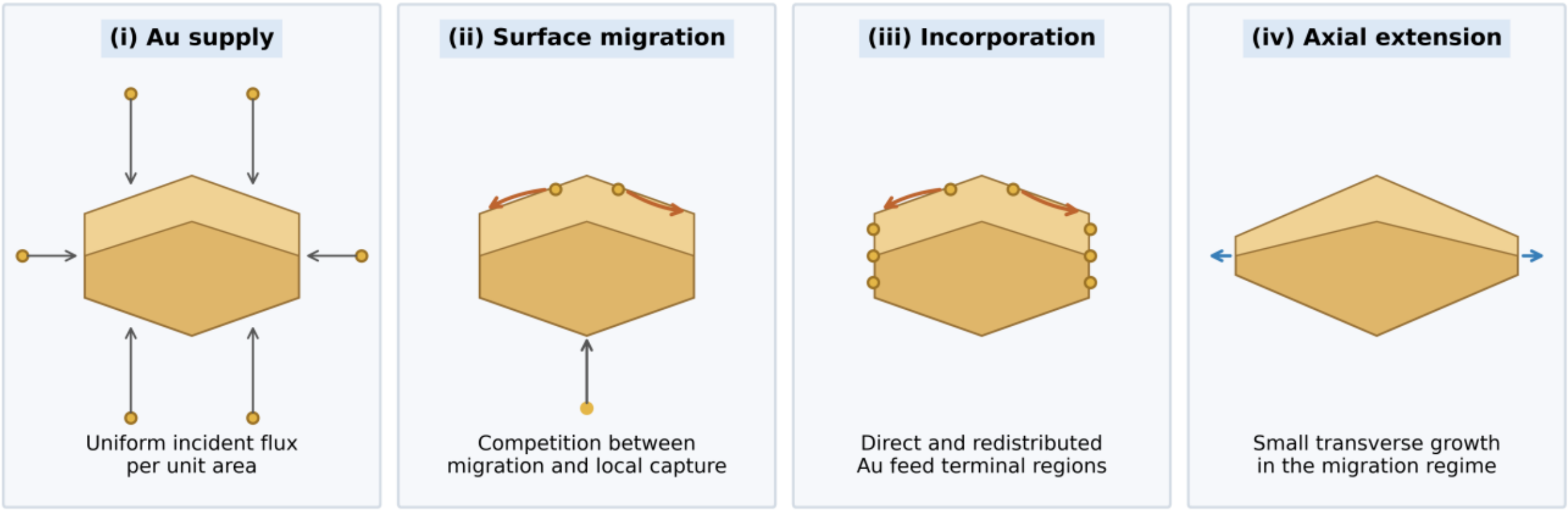

**Figure 6.** Schematic representation of the efficient terminal-capture regime for an established truncated AuNBP. Uniform incident supply is followed by competition between surface migration and local incorporation. Arrows indicate modeled pathways rather than experimentally resolved atomic trajectories.

The conservation of equatorial width is not universal. Sánchez-Iglesias and Grzelczak varied CTAB from 2 to 50 mM during overgrowth of AuNBPs initially measuring 66 × 19 nm, while maintaining CTAC at 100 mM, $Ag^+$ at 30 μM and the Au(III)-to-seed-Au molar ratio at 5.[27] The final length and width changed from 173 ± 4 and 27 ± 2 nm to 76 ± 1 and 36 ± 1 nm, respectively. The ratio of transverse to longitudinal increments consequently increased from approximately 0.075 to 1.70. The authors associate the suppression of longitudinal growth with stronger interfacial binding of bromide-containing Ag complexes relative to their chloride-containing counterparts. At low CTAB concentration, less protected tips undergo additional growth and develop rounded terminal structures. These observations motivate a finite terminal reactivity in the adatom model. A surface adatom reaching a terminal region is no longer assumed to be incorporated immediately. Instead, terminal incorporation competes with redistribution and lateral incorporation. The characteristic terminal reactivity length is defined as

$$\lambda_t = \frac{\kappa_t}{k}$$

where $\kappa_t$ is an effective terminal capture coefficient with dimensions of length per time and k is the first-order lateral incorporation rate constant with dimensions of inverse time. The extension preserves the original diffusion-incorporation balance and recovers perfect terminal capture in the limit of large terminal reactivity. In the efficient-migration limit, the width response depends on $\lambda_t$ and the instantaneous geometry. For the initial dimensions of Sánchez-Iglesias and Grzelczak, decreasing $\lambda_t$ from 20 to 2 nm increases the calculated width at L = 76 nm from 19.18 to 22.94 nm. A value of approximately 1.07 nm reproduces the observed width of 36 nm. This last value is inferred from the experimental endpoint and is not an independent prediction. For the Zhang geometry, increasing $\lambda_t$ from 100 to 500 nm reduces the calculated width at L = 125 nm from 35.57 to 33.46 nm. The derivation and sensitivity trajectories are provided in Section S7 and Figure S2.

The chemical interpretation is that inhibition of lateral incorporation, at fixed surface diffusivity and terminal capture coefficient, increases both the effective migration length and the relative terminal reactivity, favoring nearly constant width. Conversely, preferential inhibition of terminal incorporation decreases the relative terminal reactivity and favors transverse growth even when surface diffusion remains efficient. The cooperative influence of Ag and Br on Au adatom binding and atomic addition reported for SC-AuNRs by Min et al. supports the relevance of adsorbate-dependent kinetic coefficients, although binding energies cannot be identified directly with activation barriers.[28] The specific effects of PDDA and Ag-halide species on these coefficients remain to be quantified. The low-bromide overgrowth with rounded tips is not integrated beyond the domain of the prescribed geometry. The model therefore identifies the conservation of equatorial width as a particular kinetic regime rather than an intrinsic property of AuNBPs. Changes in the synthesis environment can alter the competition between local incorporation and terminal capture, producing different dimensional trajectories without requiring a prediction of facet selection. At fixed linear kinetic coefficients, the common incident flux cancels from the width-length relation. A dependence on the supply rate would require a change in those coefficients or an additional population-dependent process. The present results establish a mechanistic sensitivity and a conditional explanation of the experimental trends, rather than a quantitative prediction from reagent concentrations alone.

## 3.4. General Mechanistic Insights and Predictive Implications

The results establish a common mechanistic basis for anisotropic growth in metallic nanocrystals, in which the spatial distribution of crystalline incorporation is not necessarily determined by the initial distribution of metal supply. Two distinct origins of preferential incorporation emerge from the investigated systems. In Ag overgrowth on PdNCs, preferential incorporation sites arise dynamically through stochastic nucleation and subsequent adatom capture by existing islands. In AgNWs and AuNBPs, preferential incorporation can occur at pre-existing terminal regions, where the contribution of surface migration is amplified by particle geometry and regulated by the relative kinetics of lateral and terminal incorporation. The simulations of Ag overgrowth on PdNCs demonstrate that suppressing adatom capture substantially increases the probability of nucleation on additional faces. In contrast, the morphological trajectories of AgNWs and AuNBPs show that efficient surface migration combined with favorable terminal incorporation can sustain preferential longitudinal growth without imposing preferential metal arrival. The AuNBP model further demonstrates that preferential inhibition of terminal incorporation can promote transverse growth even under efficient surface migration. These results indicate that growth anisotropy can emerge through different manifestations of the same competition between surface migration and crystalline incorporation. Surface-active species may regulate this competition by modifying adatom generation, surface mobility, nucleation barriers, and incorporation kinetics, without necessarily acting as selective blocking agents.

The framework provides experimentally testable predictions. Increasing the supply of mobile Ag relative to island capture should favor overgrowth on additional PdNC faces. For AgNWs, increasing the effective migration length should reduce transverse growth relative to longitudinal extension. For AuNBPs, preferential inhibition of lateral incorporation should favor axial extension and reduce transverse growth, potentially leading to nearly constant equatorial width, whereas preferential inhibition of terminal incorporation should promote transverse growth.

At fixed linear kinetic coefficients, changing the incident metal flux alone should not alter the width-length trajectory. These predictions establish relationships between kinetic processes and morphological evolution that can be tested through controlled variations in synthesis conditions. Quantitative prediction directly from synthesis protocols remains dependent on the independent determination of the effective kinetic parameters.

## 4. CONCLUSIONS

The mathematical framework previously developed for SC-AuNRs was extended to three distinct metallic nanocrystal systems, establishing surface adatom migration and competitive crystalline incorporation as common mechanistic principles of anisotropic growth. For Ag overgrowth on PdNCs, the stochastic model reproduces six of the seven experimentally reported characteristic face counts, while simulations without adatom capture demonstrate its importance in restricting further nucleation and preserving symmetry breaking. For AgNWs, the competition between surface migration and local incorporation, combined with the geometric amplification of terminal capture, quantitatively describes the morphological evolution without explicitly requiring facet-selective PVP adsorption or preferential metal arrival at the tips. For AuNBPs, the competition between surface migration, lateral incorporation, and finite terminal reactivity explains how nearly constant equatorial width and substantial transverse growth can emerge as distinct kinetic regimes within the same framework. The general contribution of this framework is to distinguish the spatial distribution of metal supply from that of crystalline incorporation and to demonstrate how preferential incorporation sites can either emerge during growth or originate from the seed structure. Surface-active species can regulate growth anisotropy by modifying the kinetics of adatom generation, migration, nucleation, and incorporation. In particular, the relative inhibition of competing incorporation pathways can determine the direction and extent of morphological evolution. Although independent determination of the effective kinetic parameters remains necessary for quantitative predictions directly from synthesis protocols, the framework provides a unified physical basis for interpreting anisotropic nanocrystal growth and developing experimentally testable strategies for morphological control.

## SUPPORTING INFORMATION

Section S1 presents the mathematical derivation of surface migration, metal conservation, and competition between island nucleation and adatom capture. Section S2 describes the kinetic parametrization and stochastic implementation of selective Ag overgrowth on PdNCs. Section S3 examines the statistical selection of spatial arrangements of active facets and the influence of cooperative accessibility. Section S4 presents the morphological trajectory of AgNWs, the reconstruction of experimental dimensions, and the calibration of the effective migration length. Section S5 describes the temporal growth model, reconstruction of the effective Ag supply, conditions governing AR evolution, and limitations of the temporal parametrization. Section S6 derives the geometry, surface migration probability, coupled growth rates and metal conservation for truncated AuNBPs. Section S7 presents the numerical morphological trajectories, sensitivity to effective migration length and terminal reactivity, and comparison with experimental AuNBP dimensions. Section S8 presents the conditional probabilities of face activation, final face-count distributions and sensitivity to adatom capture in Ag overgrowth on PdNCs.

## AUTHOR INFORMATION

Corresponding Author

*E-mail: jose.adriano.ds@gmail.com

## ORCID

José Adriano da Silva: 0000-0003-3988-7924

Graphical abstract

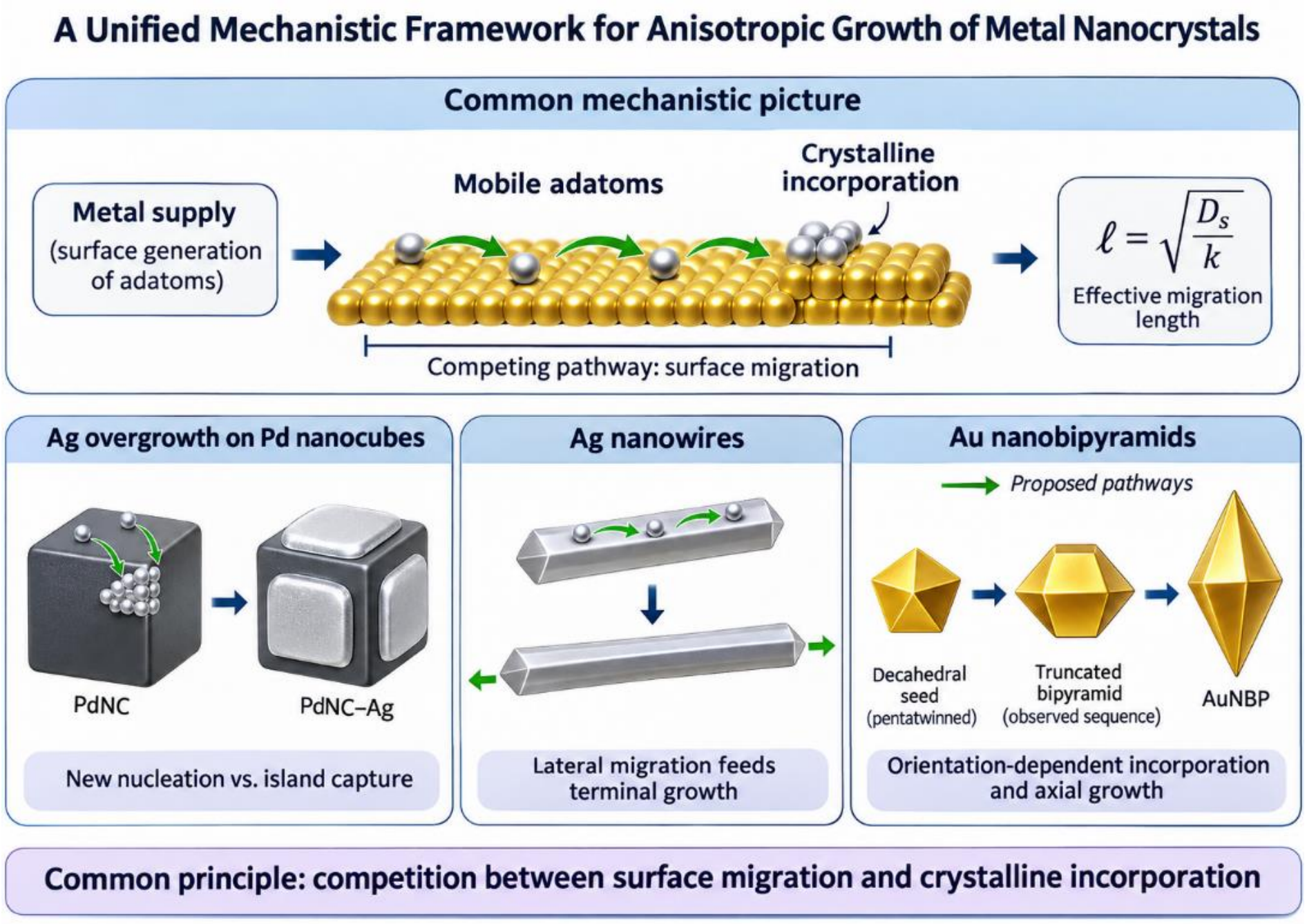

## S1. Surface migration and island nucleation

For six equal faces, let $C_i$ be the mobile population on face $i$, $F_i$ the rate of supply, $S_i$ the background incorporated population and $M_{ih}$ the population of island $h$. The adjacency matrix $A_{ij}$ equals one for faces sharing an edge and zero otherwise. Integrating the surface conservation equation over a face converts the divergence term into an edge flux. For equal face areas $A_f$, a shared edge of length $b_e$ and a transport distance $a_e$, the discrete Fickian flux from $j$ to $i$ is (Equation (S1))

$$Q_{ji} = \frac{D_s b_e}{a_e A_f}\left(C_j - C_i\right) \tag{S1}$$

The coefficient $r = D_s b_e/\left(a_e A_f\right)$ has units of inverse time. Symmetric edge conductances ensure $Q_{ji} = -Q_{ij}$, so internal exchange cancels in the total balance

$$\frac{dC_i}{dt} = F_i + r\sum_j A_{ij}\left(C_j - C_i\right) - k_i C_i - C_i\sum_h k_{ih} \tag{S2}$$

$$\frac{dS_i}{dt} = k_i C_i, \qquad \frac{dM_{ih}}{dt} = k_{ih} C_i \tag{S3}$$

Each exchange contribution appears with opposite sign on the adjacent face. Summing over all faces and adding the incorporated populations gives

$$\frac{d}{dt}\sum_i\left(C_i + S_i + \sum_h M_{ih}\right) = \sum_i F_i \tag{S4}$$

At nucleation, a critical population is removed from $C_i$ and added to a new island. This transfer leaves Equation (S4) unchanged. For a circular two-dimensional island with line energy $\lambda$, atomic areal density $\rho_{2D}$ and positive chemical driving force $\Delta\mu$, the free energy is

$$\Delta G(R) = 2\pi\lambda R - \pi R^2 \rho_{2D}\Delta\mu \tag{S5}$$

The critical radius is obtained from (Equation (S6))

$$\frac{d\Delta G}{dR} = 2\pi\lambda - 2\pi R\rho_{2D}\Delta\mu = 0 \tag{S6}$$

The second derivative is negative for positive driving force. Inserting $R^* = \lambda/(\rho_{2D}\Delta\mu)$ into Equation (S5) gives the following critical radius and barrier

$$R^* = \frac{\lambda}{\rho_{2D}\Delta\mu}, \qquad \Delta G^* = \frac{\pi\lambda^2}{\rho_{2D}\Delta\mu} \tag{S7}$$

The capture coefficient in Equation (S3) may depend on island size. A conditional geometrical approximation is $k_{cap}(M) = k_{c,ref}(M/m^*)^q$, where $m^*$ is the critical population and $k_{c,ref}$ is a reference capture coefficient. For a compact two-dimensional island, M is proportional to the square of its radius. Perimeter-proportional capture gives $q = 1/2$, whereas area-proportional capture gives $q = 1$. These are illustrative geometrical limits, not universal diffusion-controlled capture laws. For an idealized mobile population with $\Delta\mu = k_BT \ln(c/c_{eq})$, substitution of Equation (S7) into the Boltzmann factor gives the intrinsic nucleation rate for $c > c_{eq}$

$$h(c) = \nu \exp\left[-\frac{b}{\ln(c/c_{eq})}\right], \qquad b = \frac{\pi\lambda^2}{\rho_{2D}(k_BT)^2} \qquad \text{(S8)}$$

Here $\nu$ is an effective attempt frequency and b is dimensionless. In this idealized two-dimensional law, stable nucleation is set to zero at or below saturation. The numerical implementation instead uses the regularized inverse squared logarithm and the access-limited rate specified in Section S2. These are calibrated phenomenological closures, not the exact circular-nucleus result.

If the instantaneous activation rates of empty faces are $J_i$, the total hazard is $\Lambda = \sum_i J_i$. For a constant total hazard $\Lambda$ over a time step, the survival probability $p_0(t)$ satisfies $dp_0/dt = -\Lambda p_0$ with $p_0(0) = 1$. Integration yields Equation (S9). The probability of at least one event is $1 - p_0$. The implementation samples at most one event per step and is therefore a time-discretized approximation when the hazards vary

$$p_0 = \exp(-\Lambda\Delta t) \qquad \text{(S9)}$$

Conditional on an event, face $i$ is chosen with probability $J_i/\Lambda$. The event is rejected if insufficient mobile metal is available.

To isolate the competition between island capture and new nucleation, assume rapid interfacet exchange, constant total supply F, m active faces with one equivalent island per face, and a uniform background incorporation coefficient $k_b$. The total mobile population $C_m$ is the sum of the six face populations. Rapid redistribution gives $C_i \approx C_m/6$. For a local island capture coefficient $k_{cap}$, the coefficient referred to the total mobile population is $k_c = k_{cap}/6$. Summing Equation (S2) cancels interfacet exchange and gives

$$\frac{dC_m}{dt} = F - k_bC_m - mk_cC_m \qquad \text{(S10)}$$

Setting the time derivative to zero gives $C_m^* = F/(k_b + mk_c)$. In the hypothetical absence of islands, the stationary population at the same supply is $C_0^* = F/k_b$, provided $k_b > 0$. Dividing the two stationary populations gives Equation (8) of the main manuscript.

At fixed supply, the normalized population decreases as the number of active faces or the ratio $k_c/k_b$ increases. For $k_c = k_b$, one active face leaves one-half of the island-free population, whereas three active faces leave one-quarter. Increasing F increases the absolute stationary population but does not change this normalized ratio when the coefficients remain fixed. The limiting balance does not specify the spatial arrangement of active faces and is not the reduced reservoir model implemented in Section S2.

## S2. Kinetic parametrization and stochastic implementation

The model uses three variables: the amount of unreduced Ag precursor (P), the amount of reduced Ag available for surface migration, nucleation, and crystalline incorporation (C), and the amount of Ag already incorporated into crystalline islands on face $i$ ($M_i$). All three quantities are expressed in micromoles of Ag equivalents in the reaction system. For a cube edge $L$ in nm, the monolayer scale per face is $m_1 = 1.61 \times 3 \times 0.3891^3/(6L \times 0.409^2)$ in micromoles. Define $a_i = \min(M_i/m_1, 1)$ and $\theta = \sum_i a_i/6$. The reservoir equations are

$$\dot{P} = I - (r_{Pd} + r_{Ag})P, \qquad \dot{C} = r_{Pd}P - r_{cap}C \tag{S11}$$

$$\dot{M}_i = (r_{Ag}P + r_{cap}C)\frac{a_i}{\sum_j a_j} \tag{S12}$$

Before the first activation, all $a_i$ vanish and the island-growth term is defined as zero. Both $r_{\mathrm{Ag}}$ and $r_{\mathrm{cap}}$ also vanish in this state. Once at least one face is active, $\sum_i a_i / \sum_j a_j = 1$. Summing Equation (S12) therefore gives $\sum_i \dot{M}_i = r_{\mathrm{Ag}}P + r_{\mathrm{cap}}C$. Adding Equation (S11) yields (Equation (S13))

$$\frac{d}{dt}\left(P + C + \sum_i M_i\right) = I \tag{S13}$$

Nucleation transfers the critical amount $m_{\mathrm{crit}} = 20 \times 1.61 / [4(L/0.3891)^3]$ from C to one $M_i$ without changing this sum. The numerical scales $m_1$ and $m_{\mathrm{crit}}$ are effective ensemble-level conversion factors. Their dependence on cube size and the reference Pd amount is prescribed in the implementation. The critical amount is transferred from the mobile reservoir to an activated face and is not an independently determined thermodynamic critical nucleus size. These expressions should not be interpreted as exact crystallographic atom counts. The effective rate constants in inverse seconds are

$$r_{Pd} = 0.01\frac{18}{L}\frac{4.6}{V}(1 - \theta)\exp\left[\frac{0.4}{k_B}\left(\frac{1}{T_0} - \frac{1}{T}\right) + 0.4OH\right] \tag{S14}$$

$$r_{Ag} = 0.15066423\theta, \qquad r_{cap} = 0.055g(c)\sum_i a_i \tag{S15}$$

Here $V$ is bath volume in mL, $T_0 = 293.15$ K, $k_B = 8.617333262 \times 10^{-5}$ eV/K, $OH$ is nominal added NaOH in mM and $c = C/V$ is the effective mobile concentration in mM. The capture modulation is

$$g(c) = 0.25 + 0.75\frac{c^2}{c^2 + 0.005^2} \tag{S16}$$

One possible kinetic interpretation is competition between stabilization at rate $k_0 + k_2c^2$ and escape at rate $k_e$. The stabilization probability is $(k_0 + k_2c^2)/(k_0 + k_2c^2 + k_e)$. This interpretation does not establish the microscopic identity of the stabilizing species. The coefficients were calibrated retrospectively. Writing $c_*^2 = (k_0 + k_e)/k_2$ and $k_e = 3k_0$, the stabilization probability becomes (Equation (S17))

$$\frac{k_0 + k_2c^2}{k_0 + k_e + k_2c^2} = \frac{1}{4} + \frac{3}{4}\frac{c^2}{c^2 + c_*^2} \qquad \text{(S17)}$$

This algebra recovers Equation (S16), but the assumed quadratic stabilization channel is phenomenological. In Equation (S14), the Arrhenius-type factor with effective activation energy 0.4 eV and the empirical exponential factor in nominal added NaOH modify the rate of generation of mobile Ag through rPdP. Equation (S15) describes the direct contribution from reduction associated with deposited Ag and the coverage-dependent capture of mobile Ag. The activation energy is a calibrated parameter, not an independently measured barrier. The numerical prefactors in the rate laws are expressed in inverse seconds after the specified geometric and concentration factors are evaluated. The reference lengths and volumes are 18 nm and 4.6 mL. The coefficient multiplying nominal added NaOH in the exponential has units of inverse mM. The concentration scale in Equation (S16) is 0.005 mM. The coverage variables and the modulation function are dimensionless. These factors are calibrated closures, not independently measured elementary rate constants. The seven experimental conditions used for comparison differ in temperature, precursor addition protocol, nominal added NaOH concentration and PVP concentration. The cube edge (18 nm) and PVP molecular weight (approximately 10 kDa) remain fixed. These quantities are supplied as inputs rather than inferred from the final face count. The cube edge enters the monolayer and critical-nucleus scales above, the geometric factor in Equation (S14), and the geometric weights defined for the 26-region network. The intrinsic activation rate and access-limited rate are combined as

$$J_{int,i} = 17.74306314\exp\left[-\frac{1}{\ln^2(1 + cs_i/0.01)}\right], \qquad J_i = \frac{J_{int,i}J_{acc,i}}{J_{int,i} + J_{acc,i}} \qquad \text{(S18)}$$

The combined rate is the reciprocal of the sum of two effective waiting times, as expressed in Equation (S19)

$$J_i = \left(J_{\text{int},i}^{-1} + J_{\text{acc},i}^{-1}\right)^{-1} \qquad \text{(S19)}$$

This closure represents sequential access and activation at the level of mean waiting times. It does not imply that the sum of two exponential waiting times is itself exponentially distributed. The resulting effective hazard is used in the stochastic implementation. The regularized concentration scale is 0.01 mM and the intrinsic prefactor has units of inverse seconds. For $c = 0$ the intrinsic rate is zero. Let $u = PVP(M_w/10)^{-1}$, with PVP in mM of repeat units and $M_w$ in kDa. Define $B(u) = \exp[-\ln^2(u/39.2)/(2 \times 0.35^2)]$. The effective accessibility is

$$A = 0.01\exp\left[\frac{0.05}{k_B}(1/T_0 - 1/T)\right]\frac{1 + (0.1 \times 156.7)^{1.15}}{1 + (0.1u)^{1.15}}\exp\left[-0.4\left(B(u) - B(156.7)\right)\right] \quad \text{(S20)}$$

$$J_{acc,i} = A(6 - N)\frac{\exp(3n_i)}{\sum_{j \in empty}\exp(3n_j)} \qquad \text{(S21)}$$

The accessibility law is an empirical function of temperature and the numerical PVP concentration and molecular-weight inputs expressed in the specified units. Its reference concentration scales make the arguments of the exponential and power functions dimensionless. The factor 3 multiplying the neighbor count is dimensionless. Normalization over empty faces gives $\sum_{i \in \text{empty}} J_{\text{acc},i} = A(6 - N)$ for $N < 6$. When all faces are active, no further activation is allowed. The cooperative weighting is an additional hypothesis and is not derived from diffusion alone. Here $N$ is the number of active faces and $n_i$ counts their neighbors on face $i$. The spatial factor $s_i$ is obtained from a 26-region network of faces, edges and vertices. Regions are indexed by coordinates in $\{-1,0,1\}^3$ excluding the origin, with Manhattan distance one defining adjacency. With $z = 2/L$, the weights per face, edge and vertex are $(1 - 2z)^2/6$, $4z(1 - 2z)/12$ and $4z^2/8$. The sink weights on active faces are multiplied by 11. The source is the geometric weight distribution before activation and is subsequently normalized over edges adjacent to active faces. Let $\mathscr{L}$ denote the graph Laplacian of the 26-region network. $\mathscr{L}_{ij} = d_i$ for $i = j$, $-1$ for adjacent distinct regions, and 0 otherwise. Here $d_i$ is the number of neighbors of region $i$. The stationary redistribution field is obtained from Equation (S22)

$$[\text{diag}(w_{\text{sink}}) + 0.1\mathscr{L}]\, s = f \tag{S22}$$

The geometric weights are dimensionless and sum to unity before the sink enhancement. The field is a dimensionless redistribution factor rather than a measured concentration. The coefficient 0.1 and the active-face sink multiplier are effective network parameters. The face components are used in Equation (S18). This network and the cooperative access rule are phenomenological closures rather than atomistic calculations. The accessibility in Equation (S20) includes a separate Arrhenius-type factor with effective activation energy 0.05 eV and depends on PVP concentration and molecular weight. At the fixed molecular weight used here, decreasing PVP concentration over the experimental range increases accessibility. Equations (S18)-(S22) combine the effective mobile concentration, spatial field and accessibility to determine the activation rates of uncovered faces. The cooperative access rule and spatial field affect the relative probabilities of selecting these faces. Because seed size and PVP molecular weight are fixed in the seven conditions, their individual effects are not tested by this comparison. The numerical precision of the calibrated prefactors in Equations (S15) and (S18) is retained for reproducibility and does not imply equivalent physical accuracy.

The numerical implementation was independently reconstructed from the reported equations and kinetic parameters. The initial bath volume was 4.6 mL, with 0.35 mM Pd and 5.7 mM ascorbic acid. The dose was 1.1 mL of 3.6 mM $AgNO_3$, followed by 120 s of reaction. For an injection rate R in mL/h, the injection duration was 3960/R seconds. Precursor consumption and capture were evaluated using exponential depletion factors. A maximum of one activation event was sampled per time step. Sensitivity tests supported a 10% increase in the effective capture coefficient, while the remaining parameters and mathematical mechanisms were retained. The results reported in Figure 1b were obtained with the revised capture coefficient of 0.055 $s^{-1}$, using 512 trajectories per condition, a time step of 0.25 s and random seed 1941. The revised parametrization reproduced the experimentally reported characteristic face counts in six of the seven conditions. Numerical mass conservation and non-negativity were verified. Full convergence of the probability distributions and independent predictive validation remain to be established.

The total Ag dose is 3.96 μmol. For single addition it is supplied at the beginning; for continuous injection it is supplied over 3960 s at 1 mL/h or 132 s at 30 mL/h. The bath volume increases with the added solution. Each trajectory begins with no active faces, no mobile Ag and no incorporated Ag. At each time step, precursor consumption is partitioned between the mobile reservoir and existing islands, and capture transfers mobile Ag to the islands. The direct and captured amounts are distributed according to effective island coverage. The activation rates of uncovered faces are then evaluated, and an event is sampled using the hazard rule in Section S1. If sufficient mobile Ag is available, the selected face receives the critical amount and its activation state is updated. Each trajectory yields an integer final active-face count; the mode of the 512 counts is plotted in Figure 1b. This procedure uses a common calibrated parametrization for all seven conditions, rather than independently predicting the kinetic coefficients from solution chemistry.

## S3. Spatial arrangement and statistical selection of active facets

For six equivalent faces there are 64 binary occupation masks. For two occupied faces, 12 of the 15 possible pairs share an edge. For three occupied faces, eight of the 20 possible triples meet at a common vertex. For four occupied faces, a compact configuration is defined here by the two remaining empty faces sharing an edge. Equal-probability sampling therefore gives compact fractions of 0.8, 0.4 and 0.8 for two, three and four occupied faces, respectively. The total numbers of configurations for two, three and four active faces are $\binom{6}{2} = 15$, $\binom{6}{3} = 20$ and $\binom{6}{4} = 15$. The compact counts follow from the 12 cube edges, eight vertices and 12 adjacent pairs of remaining empty faces, respectively. In the cooperative rule, a compact triple can arise only from an adjacent pair. A noncompact triple contains an opposite pair, and only one of its three possible next activations leaves an opposite empty pair. This gives the conditional probabilities used in Equations (S23)-(S25).

A cooperative access rule assigns a weight $r^{n_i}$ to each empty face, where $r = \exp(\eta)$ and $n_i$ counts active neighbors. After the first event, four adjacent faces have weight $r$ and the opposite face has weight one. The probability of a compact pair is therefore

$$A_2 = \frac{4r}{4r + 1} \qquad (S23)$$

Given an adjacent pair, two empty faces have two active neighbors and two have one. Only the former produce a compact triple. Hence

$$A_3 = A_2 \frac{2r^2}{2r^2 + 2r} = A_2 \frac{r}{r + 1} \qquad (S24)$$

A compact triple necessarily yields a compact four-face configuration. For a noncompact triple, two candidate faces produce compact configurations with weight $r^3$ each, while one produces a noncompact configuration with weight $r^2$. Consequently,

$$A_4 = 1 - \frac{1 - A_3}{2r + 1} \qquad (S25)$$

These probabilities describe the isolated cooperative rule and are not measured morphology frequencies. In the full kinetic implementation the spatial concentration field can modify the relative activation rates. Diffusion toward an existing island alone does not imply preferential activation of adjacent faces, so the cooperative access term is an additional hypothesis.

## S4. Morphological trajectory and calibration of silver nanowire growth

The first-passage and cylindrical mass-balance derivations follow ref 3 of the main manuscript and are applied here to an elongated Ag seed with Ag-specific effective kinetic coefficients. Let $x$ denote the axial coordinate measured from the wire center and $p(x)$ the probability of reaching either terminal region before local incorporation. Under premises (ii), (iii), (iv), (vi) and (vii), axial diffusion over a short interval $\Delta t$ produces a mean displacement of zero and a mean-square displacement of $2D_s\Delta t$. The probability of surviving local incorporation is $1 - k\Delta t$ to first order. Expanding the survival-weighted mean of $p$ at the displaced position gives $p(x) = (1 - k\Delta t)[p(x) + D_s p''(x)\Delta t] + o(\Delta t)$. Subtracting $p(x)$, dividing by $\Delta t$ and taking the limit gives the backward diffusion equation. Perfect terminal capture supplies the boundary conditions

$$D_s \frac{d^2p}{dx^2} - kp = 0, \qquad p\left(-\frac{L}{2}\right) = p\left(\frac{L}{2}\right) = 1 \tag{S26}$$

Using the migration length $\ell$ defined in Equation (4) of the main manuscript, Equation (S26) reduces to $p'' = p/\ell^2$. Its general solution is a linear combination of $\cosh(x/\ell)$ and $\sinh(x/\ell)$. Symmetry eliminates the odd term, and the terminal boundary condition fixes the coefficient of the even term, giving

$$p(x) = \frac{\cosh(x/\ell)}{\cosh\left(L/(2\ell)\right)} \tag{S27}$$

Under premises (iv) and (v), the lateral area per unit axial length and the arrival flux are uniform. Averaging Equation (S27) over the interval from $-L/2$ to $L/2$ gives Equation (9) of the main manuscript. The integral of $\cosh(x/\ell)$ is $\ell \sinh(x/\ell)$, so the mean probability is $(2\ell/L) \tanh(L/(2\ell))$. Premises (i), (iii), (iv-vii) determine the partition of incoming metal. The lateral area is $\pi dL$ and the combined terminal area is $\pi d^2/2$. The lateral incorporation rate is $F\pi dL(1 - P_m)$, while the terminal incorporation rate is $F\pi d^2/2 + F\pi dLP_m$. With $\Omega$ denoting the atomic volume of Ag, the lateral volume increment per unit time is $(\pi dL/2)(dd/dt)$, and the terminal increment is $(\pi d^2/4)(dL/dt)$. Equating each increment to $\Omega$ times its corresponding incorporation rate, as in Section 2.2, yields Equations (10) and (11) of the main manuscript. Conservation follows by differentiating the cylindrical volume $V = \pi d^2L/4$. The two contributions are $(\pi dL/2)(dd/dt)$ and $(\pi d^2/4)(dL/dt)$. Substitution of Equations (10) and (11) gives $dV/dt = \Omega F(\pi dL + \pi d^2/2)$. The migration contributions cancel because surface transport redistributes rather than creates metal. Dividing Equation (10) by Equation (11) of the main manuscript eliminates the common positive supply flux and gives the morphological trajectory in Equation (S28) below. This elimination is valid during intervals of positive supply. The effective migration length is held constant over the modeled interval. The trajectory determines diameter as a function of length but does not independently determine the time evolution. For temporal fitting, the additional phenomenological closure in premise (viii) is specified in Section S5.

The cylindrical first-passage and growth-rate derivations follow ref 3 of the main manuscript. Dividing Equations (10) and (11) eliminates the common positive supply and gives

$$\frac{dd}{dL} = \frac{1 - P_m}{1 + 2LP_m/d} \tag{S28}$$

$$P_m = \frac{\tanh z}{z}, \qquad z = \frac{L}{2\ell} \tag{S29}$$

The objective for the two calibration observations is

$$E(\ell) = \sum_{i=2}^{3} [d_{\text{model}}(L_i, \ell) - d_i]^2 \tag{S30}$$

| **Time (min)** | ***L* (μm)** | **AR** | ***d* inferred (nm)** | ***d* model (nm)** |
| --- | --- | --- | --- | --- |
| 17 | 14.41 | 83.60 | 172.37 | 172.37 |
| 30 | 19.96 | 108.05 | 184.73 | 186.13 |
| 40 | 24.55 | 121.63 | 201.84 | 201.18 |
| 70 | 27.69 | 128.87 | 214.87 | 213.53 |

**Table S1.** Reconstructed dimensions and calculated effective diameters. The first point is an initial condition, the next two are calibration points and the last is reserved. Independent numerical reconstruction confirmed an effective migration length of 6.822 μm using RK45 with relative tolerance $10^{-10}$ and absolute tolerance $10^{-9}$ nm. Small differences from earlier reported values reflect rounding of the graphical input. No experimental uncertainty was assigned to these estimates.

## Numerical construction of the morphological trajectories in Figure 3

The input observations are listed in Table S1. The effective experimental diameter is calculated as 1000 times the reported length in micrometres divided by the reported AR, giving the diameter in nanometres. For integration of Equation (S28), length and diameter must be expressed in consistent units. The initial condition is the reconstructed diameter at $L = 14.41$ μm. For each trial positive migration length, the terminal capture probability is evaluated from Equation (S29) at the current length, and Equation (S28) is integrated from the initial length to the two calibration lengths, 19.96 and 24.55 μm. The migration length is selected by minimizing Equation (S30), using only the corresponding reconstructed diameters. The final observation at 27.69 μm is not included in the objective function. Using the resulting effective migration length of approximately 6.822 μm, the same initial-value problem is integrated over the full observed length interval with RK45, using relative tolerance $10^{-10}$ and absolute tolerance $10^{-9}$ nm when diameter is expressed in nanometres. The continuous solution for diameter is plotted in Figure 3a. At every evaluated length, the calculated AR is the length divided by the calculated diameter in consistent units. This transformation generates Figure 3b without a separate fit. The reserved observation tests the diameter at the measured final length. Neither curve requires a time-dependent supply law, because the common positive supply cancels in Equation (S28). The temporal reconstruction is considered separately in Section S5. Numerical conservation was verified by comparing the increase in nanowire volume with the integrated incident metal supply. The maximum relative discrepancy was approximately $1.9 \times 10^{-11}$. Numerical convergence was also examined by varying the relative integration tolerance between $10^{-5}$ and $10^{-9}$. The maximum dimensional discrepancy relative to the reference integration remained below 0.034 nm. These results confirm numerical consistency within the cylindrical approximation. The conservation test concerns the metal supplied to the modeled nanowire and does not establish a global precursor balance for the reaction medium.

## S5. Temporal closure and limitations

The temporal closure follows the phenomenological supply law used in ref 3 of the main manuscript

$$2\Omega F(t) = B \exp[-(t - t_0)/\tau_F] \tag{S31}$$

Here $\tau_F$ is the supply decay time and is distinct from the mobile-adatom lifetime $1/k$. Numerical reconstruction using the previously reported global-fit parameters ($\ell$ = 6.768 µm, $B$ = 4.631 nm/min and $\tau_F$ = 26.18 min) reproduced root-mean-square residuals of 0.656 µm in length and 2.868 nm in diameter for the three points after initialization. These are fitted results rather than independent predictions. Recalibration using only the observations at 17, 30 and 40 min (the first as initialization), with equally weighted relative residuals in length and diameter, drove $\tau_F$ to the upper search bound of 100000 min. The extrapolated dimensions at 70 min were 36.36 µm and 256.53 nm, with relative deviations of +31.30% and +19.39%, respectively. Alternative residual scalings also drove $\tau_F$ to the upper bound, with length errors of +33.81% to +36.99% and diameter errors of +8.23% to +20.03%. Thus the early observations favor an approximately constant effective supply within this closure, but the resulting extrapolation fails to capture the subsequent slowdown. To examine the supply independently of its assumed temporal form, define the cumulative effective supply coordinate s, with units of length (Equation (S32))

$$s(t) = 2\Omega \int_{t_0}^{t} F(u)du \tag{S32}$$

For positive supply, applying the chain rule to Equations (10) and (11) of the main manuscript yields Equations (S33) and (S34)

$$\frac{dd}{ds} = 1 - P_m, \quad \frac{dL}{ds} = 1 + \frac{2LP_m}{d} \tag{S33}$$

$$\frac{ds}{dL} = \frac{1}{1 + \frac{2LP_m}{d}} \tag{S34}$$

Integration along the morphological trajectory with $\ell$ = 6.8224 µm and the initial dimensions in Table S1 gives cumulative supply coordinates of 0, 42.609, 77.500 and 102.214 nm at 17, 30, 40 and 70 min, respectively. The interval-averaged effective supply is the increment in s divided by the interval duration. The resulting rates are 3.278, 3.489 and 0.824 nm/min for the intervals 17-30, 30-40 and 40-70 min, respectively (Figure S1).

The reconstructed rates suggest an approximately sustained early supply followed by a pronounced decrease. A strictly decreasing exponential cannot reproduce the nominal increase between the first two intervals, although the significance of that increase cannot be assessed without experimental uncertainties. The inferred supply is conditional on the observed lengths and the assumed migration model; it is not an independent measurement of precursor reduction. The late decrease may reflect changes in precursor availability or reduction and incorporation kinetics, but the available observations do not identify a unique microscopic cause or justify an additional fitted temporal law. Differentiating the AR: $R = L/d$ with respect to time using the quotient rule yields Equation (S35)

$$\frac{dR}{dt} = \frac{1}{d}\left(\frac{dL}{dt} - R\frac{dd}{dt}\right) \qquad \text{(S35)}$$

Substituting Equations (10) and (11), as in ref 3 of the main manuscript, yields

$$\frac{dR}{dt} = \frac{2\Omega F}{d}\left[1 + R(3P_m - 1)\right] \qquad \text{(S36)}$$

For positive supply, the AR increases whenever the bracketed expression in Equation (S36) is positive. For $P_m < 1/3$, the boundary between increasing and decreasing AR is $R = 1/(1 - 3P_m)$. For $P_m \geq 1/3$, the AR increases for any positive R. This result is independent of the temporal supply law for positive $F$. It does not imply that a maximum must be reached during any particular experiment. The effective migration length may incorporate the influence of surface chemistry and structural defects, but the present formulation does not separately identify those contributions.

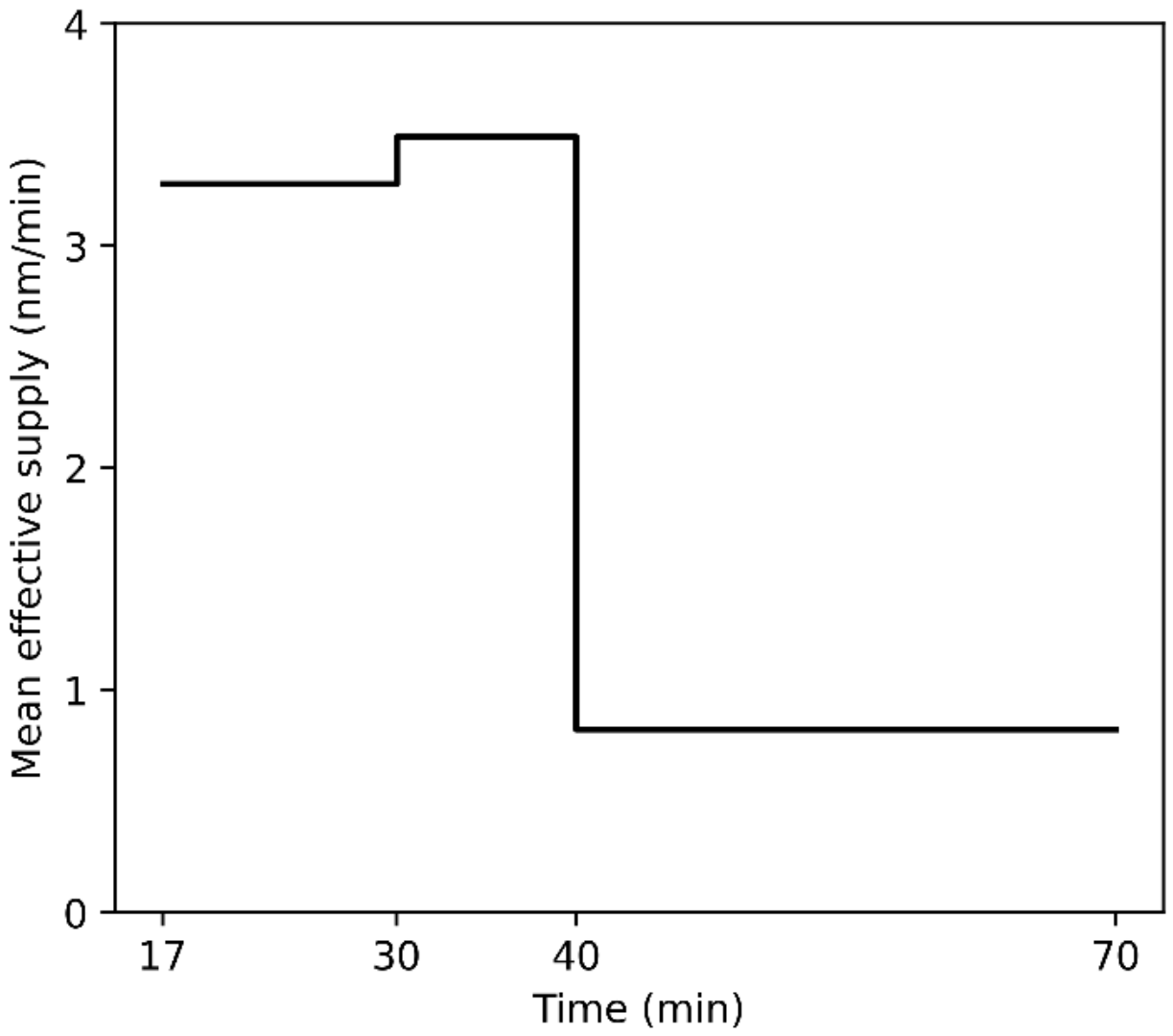

**Figure S1.** Interval-averaged effective Ag supply reconstructed from the observed nanowire lengths and the morphological trajectory at fixed migration length. Horizontal segments represent interval means, not instantaneous rates or directly measured precursor reduction rates. No experimental uncertainty was assigned to the graphical input.

## S6. Surface migration and coupled morphological evolution of truncated AuNBPs

The established particle is represented by two identical pentagonal frusta joined at their larger bases. Let $R = W/2$ be the equatorial circumradius, $H = L/2$ the axial half-length and $R_t =$ rR the terminal circumradius. The angle α is measured between the inclined surface and the axial direction in the plane perpendicular to an equatorial edge. For the ideal $\{11j\}$ orientation, the angle between the facet normal and the [110] axis is $\pi/2 - \alpha$. The FCC scalar product gives $\tan \alpha = \frac{\sqrt{2}}{j}$. The radial apothem decreases by $H \tan \alpha$ between the equator and the terminal plane

$$r = 1 - \frac{L}{\rho * W}, \quad \rho * = \frac{\cos(36°)}{\tan \alpha}, \quad s = \frac{H}{\cos \alpha} \quad \text{(S37)}$$

Each inclined face is a trapezoid with parallel edges $W \sin 36°$ and $rW \sin 36°$ and slant height s. Summing the ten trapezoids and the two terminal pentagons gives

$$A_s = 5Ws(1 + r)\sin 36° \quad \text{(S38)}$$

$$A_t = \frac{5}{4} W^2 r^2 \sin 72° \quad \text{(S39)}$$

$$\frac{A_s}{A_t} = \frac{2s(1+r)}{Wr^2 \cos 36°} \quad \text{(S40)}$$

Let x denote distance along the inclined surface from the equator, with $0 \leq x \leq s$. The effective transverse width $w(x)$ is proportional to the local perimeter. The constant proportionality cancels in the diffusion equation and area-weighted average

$$w(x) = w_0 \left[1 - \frac{(1-r)x}{s}\right] \quad \text{(S41)}$$

In the reduced one-dimensional description, the backward equation for the probability $P(x)$ of terminal capture before local incorporation is

$$D_s \frac{[w(x)P'(x)]'}{w(x)} - kP(x) = 0 \quad \text{(S42)}$$

$$P'(0) = 0, \quad P(s) = 1, \quad \ell = \sqrt{\frac{D_s}{k}} \quad \text{(S43)}$$

The first boundary condition follows from equatorial symmetry, and the second represents perfect terminal capture. Uniform incident supply per unit area gives the area-weighted mean probability

$$P_m = \frac{\int_0^s w(x)P(x)\,dx}{\int_0^s w(x)\,dx} \quad \text{(S44)}$$

For numerical evaluation, define $y = 1 - (1 - r)x/s$ and $c = s/[(1 - r)\ell]$. Equation (S42) reduces to the modified Bessel equation

$$\frac{d^2P}{dy^2} + \frac{1}{y}\frac{dP}{dy} - c^2P = 0 \quad \text{(S45)}$$

Using the zero derivative at $y = 1$ and $P(r) = 1$ gives the following expression, where $I_n$ and $K_n$ are modified Bessel functions

$$Q(y) = K_1(c)I_0(cy) + I_1(c)K_0(cy) \quad \text{(S46)}$$

$$P(y) = Q(y)/Q(r) \quad \text{(S47)}$$

The normal advancement velocities are obtained by assigning the fraction $1 - P_m$ of the lateral supply to lateral incorporation and the remaining fraction to terminal incorporation. Direct terminal supply is added to the transferred flux

$$v_s = \Omega F(1 - P_m), \quad v_t = \Omega F[1 + \frac{A_s}{A_t} P_m] \tag{S48}$$

The terminal planes advance along the axis. At the equator, normal displacement of the inclined planes changes the apothem by $v_s/\cos \alpha$ per unit time. Conversion from apothem to circumradius gives

$$\frac{dL}{dt} = 2v_t, \quad \frac{dW}{dt} = \frac{2v_s}{\cos 36° \cos \alpha} \tag{S49}$$

These are Equations (14) and (15) of the main manuscript. Their ratio yields Equation (16). The volume of the two frusta is

$$V = \frac{5}{24} W^2 L \sin 72° (1 + r + r^2) \tag{S50}$$

For a fixed orientation, differentiation of Equation (S50) with $r$ from Equation (S37) gives $dV/dt = A_s v_s + A_t v_t$. Substituting Equation (S48) yields

$$\frac{dV}{dt} = \Omega F(A_s + A_t) \tag{S51}$$

Thus all Au supplied to the modeled particle is conserved within the deposition-only approximation. This is not a global precursor balance for the reaction medium. The effective diffusion description averages over terraces, steps and edges and does not resolve their individual rates. The model does not determine the microscopic origin of terminal capture or the selection of the inclined orientation.

## S7. morphological trajectories and comparison with AuNBP dimensions

The direct synthesis reported by Zhang et al. (ref 23 in main text) provides approximate graphical dimensions from Figure 2b. The initial etching stage is excluded. The calculation starts at the 2 h observation with $L_0 = 47.5$ nm and $W_0 = 33$ nm. The subsequent graphical lengths are approximately 71, 83 and 125 nm at 4, 6 and 10 h, respectively, with widths of approximately 33 nm. The final textual length of $120.7 \pm 2.5$ nm is not substituted for the graphical length in this comparison. The width convention is identified with the ideal equatorial circumdiameter for the reduced geometry. For each trial migration length of 20, 40, 80 and 160 nm, Equation (16) is integrated using the fixed {117} envelope. At each integration step, $r$, $s$ and the area ratio are recalculated from Equations (S37)-(S40). The capture probability is evaluated using Equations (S44), (S46) and (S47), with 64-point Gauss-Legendre quadrature over $x/s$ from zero to one. Exponentially scaled Bessel functions and logarithmic evaluation are used to avoid numerical overflow. The initial-value problem is solved with RK45, relative tolerance $10^{-10}$, absolute tolerance $10^{-11}$ nm and maximum length increment 0.2 nm. The calculated AR is $L/W$ at each length. No migration length is fitted and no observation is designated as a reserved validation point.

**Table S2.** Approximate experimental widths and calculated widths (nm) for the fixed {117} envelope. All lengths are graphical input values.

| L (nm) | Experiment | $\ell = 20$ | $\ell = 40$ | $\ell = 80$ | $\ell = 160$ |
| --- | --- | --- | --- | --- | --- |
| 47.5 | 33 | 33.00 | 33.00 | 33.00 | 33.00 |
| 71 | 33 | 35.07 | 33.58 | 33.15 | 33.04 |
| 83 | 33 | 36.17 | 33.87 | 33.22 | 33.06 |
| 125 | 33 | 39.42 | 34.54 | 33.38 | 33.09 |

The calculated final widths decrease from 39.42 to 33.09 nm as the migration length increases from 20 to 160 nm. The latter gives an AR of 3.777 at L = 125 nm, compared with the reconstructed value of 3.788. These results demonstrate conditional agreement with the nearly constant width. The graphical data do not establish measurement-level accuracy or independently constrain the migration length. The model predicts width at a specified length rather than length at a specified time. The fixed {116} geometry has a smaller limiting AR (approximately 3.43 rather than 4.00). For sufficiently efficient migration the terminal truncation disappears before the final observed length is reached. Integration must stop at this geometric boundary. This is a geometric restriction, not a prediction of facet selection. A separate temporal supply law and independent kinetic parameters would be required for prediction of dimensions directly from synthesis conditions.

## Finite terminal reactivity and sensitivity of equatorial growth

The perfect-capture solution of Equations (S42)-(S47) is denoted by $P_\infty(x)$. To account for incomplete incorporation at the terminal boundary, the condition $P(s) = 1$ is replaced by a radiation boundary condition, while equatorial symmetry is retained.

$$D_s P'(s) = \kappa_t [1 - P(s)] \quad (S52)$$

Here $\kappa_t$ has dimensions of length per time. Define the effective migration length and the terminal reactivity length by

$$\ell = \sqrt{\frac{D_s}{k}}, \quad \lambda_t = \frac{\kappa_t}{k} \quad (S53)$$

Linearity and the homogeneous equatorial condition give $P(x) = qP\infty(x)$. Substitution into Equation (S52) yields

$$q = \frac{\kappa_t}{\kappa_t + D_s P_\infty{}'(s)}, \quad P_m = qP_{m,\infty} \quad (\text{S54})$$

The directly supplied terminal adatoms are assumed to experience the same eventual capture probability q as adatoms starting at the terminal boundary. Uncaptured atoms are assigned to lateral incorporation. This is a conservative effective closure rather than an independently resolved terminal diffusion model. The normal velocities are

$$v_s = \Omega F[1 - P_m + \frac{A_t}{A_s}(1 - q)] \quad \text{(S55)}$$

$$v_t = \Omega F[q + \frac{A_s}{A_t}P_m] \quad \text{(S56)}$$

Substitution into the volume derivative following Equation (S50) gives $A_s v_s + A_t v_t = \Omega F(A_s + A_t)$. Thus the extension conserves the supplied Au and recovers Equation (S48) as $\kappa_t$ tends to infinity. In the limit where the effective migration length is much larger than the characteristic lateral migration distance, at fixed $\lambda_t$, P becomes spatially uniform. Integrating Equation (S42) after multiplication by $w(x)$, using Equation (S52), gives $\kappa_t w(s)(1 - q) = kq \int_0^s w(x)\, dx$. With the linear width profile of Equation (S41), the result is

$$q \simeq P_m \simeq \frac{\lambda_t}{\lambda_t + h_g}, \quad h_g = \frac{s(1 + r)}{2r} \quad \text{(S57)}$$

Using Equations (S49), (S55), (S56) and (S57), the width-length relation in this limit simplifies to

$$\frac{dW}{dL} = \frac{W - L/\rho *}{4\lambda_t \cos \alpha} \quad \text{(S58)}$$

For constant $\lambda_t$ and fixed orientation, define $z = 4\lambda_t \cos \alpha$. Integration from the initial dimensions $L_0$ and $W_0$ yields

$$W(L) = \frac{L + z}{\rho *} + [W_0 - \frac{L_0 + z}{\rho *}] \exp[(L - L_0)/z] \quad \text{(S59)}$$

The expression is evaluated only for positive terminal truncation and within the intended bipyramidal morphology. Figure S2 uses $j = 7$ throughout as an illustrative fixed geometrical envelope, without implying that the experimental particles exhibit this particular facet orientation. Panel (a) uses the graphical initial dimensions of Zhang et al. and trial $\lambda_t$ values of 20, 100, 500 and 2000 nm. Panel (b) uses the initial dimensions of Sánchez-Iglesias and Grzelczak and trial values of 2, 5 and 20 nm, together with $\lambda_t = 1.06944$ nm inferred by solving W(76 nm) = 36 nm. Direct evaluation of Equation (S59) and numerical integration of Equation (S58) with relative tolerance $10^{-11}$ and absolute tolerance $10^{-12}$ nm agree to the displayed precision. The inferred value is conditional on the efficient-diffusion approximation, prescribed geometry and conservative closure. No independent concentration-to-rate calibration is implied.

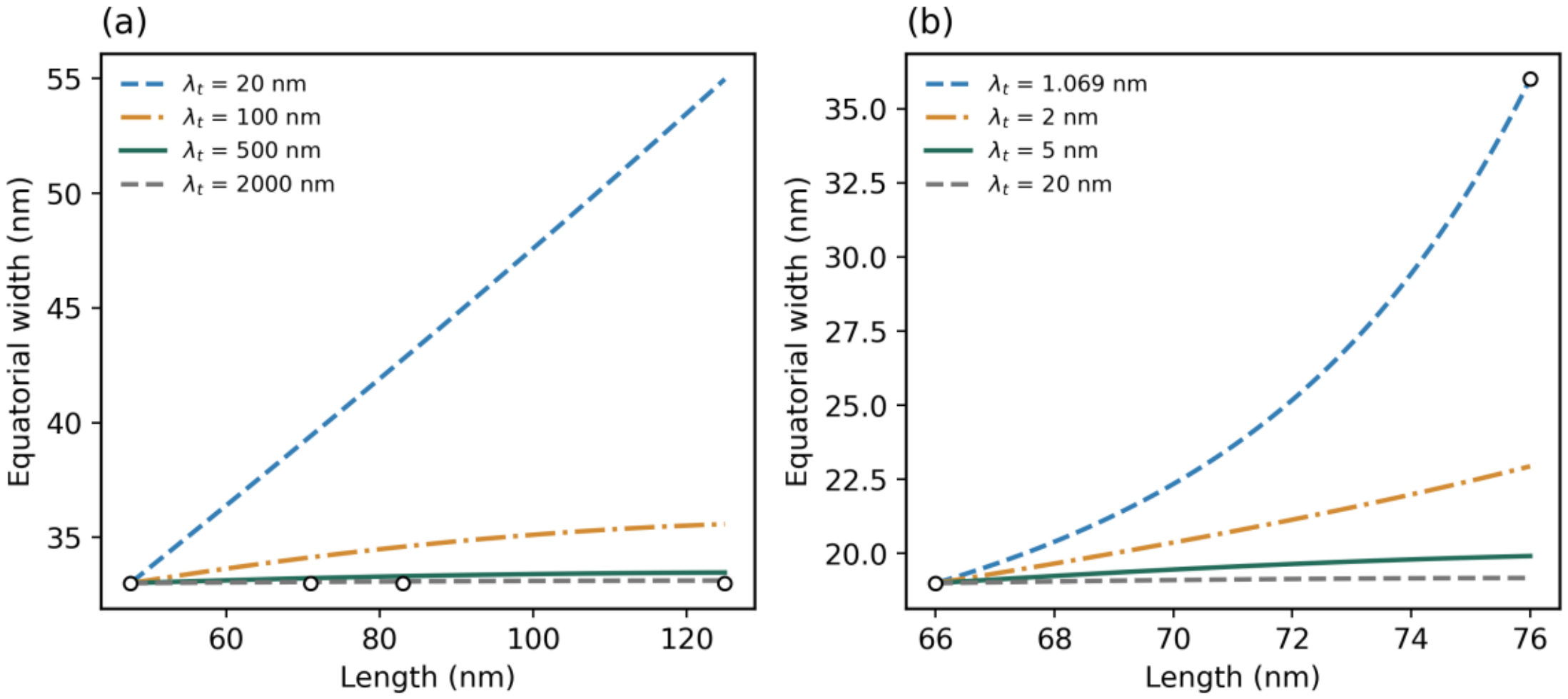

**Figure S2.** Sensitivity of equatorial width to finite terminal reactivity in the efficient-migration limit. (a) Initial dimensions and graphical observations of Zhang et al. (b) Initial dimensions and high-CTAB endpoint of Sánchez-Iglesias and Grzelczak. Open circles denote experimental dimensions. Only the 1.069 nm curve is inferred from the final experimental width. All other curves are sensitivity tests. The low-CTAB rounded-tip endpoint is outside the scope of this fixed-envelope calculation.

## S8. Conditional face activation and capture sensitivity

A trajectory is one simulated growth history of a PdNCs. At each time step, the precursor and mobile Ag populations are updated, existing deposits grow, and a random activation event may establish a stable nucleus on an uncovered face. Repeating this procedure yields a distribution of final active-face counts. Because activation is irreversible in the model, reaching m active faces is equivalent to ending with at least m active faces. Let $H_n$ be the number of trajectories ending with n active faces. The conditional probability of activating an additional face before the end of the reaction is

$$Q_m = \frac{\sum_{n=m+1}^{6} H_n}{\sum_{n=m}^{6} H_n} \quad (m = 1, \ldots, 5) \tag{S60}$$

The probability is undefined when the denominator vanishes. It includes the remaining reaction time and the distribution of states at which m faces are reached. It is not an instantaneous nucleation rate. Rarely visited states have greater sampling uncertainty.

For condition 3, Table S3 gives 4, 93, 241, 150, 23 and 1 trajectories ending with one through six active faces, respectively. Of the 415 trajectories that reached three faces, 174 reached at least four. Thus $Q_3$ = 174/415 = 41.93%. The other 241 trajectories stopped at three faces, giving a conditional stopping probability of 58.07%. Likewise, $Q_1$ = 508/512 = 99.22% and $Q_2$ = 415/508 = 81.69%. The probability of ending with exactly m active faces is obtained by multiplying the probabilities of reaching each successive face count and then stopping at m. Since every trajectory reached at least one face, the general expression is

$$P(N_f = m) = (1 - Q_m) \, Q_1 \, Q_2 \, \ldots \, Q_{m-1} \tag{S61}$$

Here $Q_6 = 0$, and the empty product for $m = 1$ equals one. If no trajectory reaches $m$ faces, its final probability is zero and the corresponding conditional transition is undefined. For condition 3, the probability of ending with three faces is $(508/512) \times (415/508) \times (241/415) = 241/512 = 47.07\%$. The complete final distribution for one through six faces is 0.78%, 18.16%, 47.07%, 29.30%, 4.49% and 0.20%. Three faces are therefore the mode plotted in Figure 1b. This calculation uses the chain rule of conditional probability and does not assume independent activation events. Because the probabilities were extracted from the final distributions, the reconstruction is an identity, not an independent validation. The numerical reconstruction uses the parameters in Section S2, including the $0.01\ \mathrm{s}^{-1}$ prefactor in Equation (S14) and the accessibility function as printed in Equation (S20). The source in Equation (S22) is distributed over the union of edges adjacent to active faces, in proportion to their geometric weights. Each condition uses 512 trajectories, a 0.25 s step and random seed 1941 (NumPy default_rng). In the capture-suppressed calculation, the $0.055\ \mathrm{s}^{-1}$ prefactor in Equation (S15) is set to zero. The direct reduction term, spatial redistribution field, active-face sink enhancement and accessibility law are retained. This intervention isolates reservoir capture rather than removing all spatial migration effects. No parameters are refitted. The maximum final Ag balance error is $1.14 \times 10^{-12}$ μmol across the calculations.

**Table S3.** Final face-count frequencies (number of trajectories) and mean face count for the full and capture-suppressed models. No trajectory ended with zero active faces.

| Cond. | Model | 1 | 2 | 3 | 4 | 5 | 6 | Mean |
| --- | --- | --- | --- | --- | --- | --- | --- | --- |
| 1 | Full | 418 | 87 | 5 | 2 | 0 | 0 | 1.20 |
| 1 | No capture | 0 | 0 | 0 | 0 | 0 | 512 | 6.00 |
| 2 | Full | 214 | 218 | 75 | 4 | 1 | 0 | 1.75 |
| 2 | No capture | 0 | 0 | 0 | 0 | 0 | 512 | 6.00 |
| 3 | Full | 4 | 93 | 241 | 150 | 23 | 1 | 3.19 |
| 3 | No capture | 4 | 12 | 41 | 147 | 194 | 114 | 4.67 |
| 4 | Full | 0 | 1 | 48 | 212 | 207 | 44 | 4.48 |
| 4 | No capture | 0 | 0 | 1 | 1 | 44 | 466 | 5.90 |
| 5 | Full | 0 | 0 | 6 | 90 | 254 | 162 | 5.12 |
| 5 | No capture | 0 | 0 | 0 | 0 | 3 | 509 | 5.99 |
| 6 | Full | 0 | 0 | 0 | 24 | 197 | 291 | 5.52 |
| 6 | No capture | 0 | 0 | 0 | 0 | 1 | 511 | 6.00 |
| 7 | Full | 0 | 122 | 332 | 55 | 2 | 1 | 2.88 |
| 7 | No capture | 0 | 2 | 7 | 32 | 178 | 293 | 5.47 |

The physical meaning of the capture intervention can be illustrated by condition 1. In the full model, 418 of 512 trajectories end with one active face. When reservoir capture is disabled, all 512 end with six active faces. The existing islands can still grow through direct reduction associated with Ag, but they no longer remove mobile Ag through the reservoir capture term. Consequently, the competition for mobile Ag between existing islands and new nuclei is altered. This test isolates one kinetic pathway and does not imply that all surface diffusion or all incorporation processes have been removed. The intervention is a counterfactual sensitivity test and can leave a substantial mobile reservoir at the end of the reaction. It does not represent a separate experimentally validated synthesis protocol. Full time-step convergence and independent validation remain outstanding.